\documentclass{article}
\usepackage{iclr2027_conference,times}

\usepackage{hyperref}
\usepackage{url}

\usepackage[utf8]{inputenc}
\usepackage[T1]{fontenc}
\usepackage{microtype}
\usepackage{amsmath,amssymb,amsthm}
\usepackage{bm}
\usepackage{booktabs}
\usepackage{multirow}
\usepackage{graphicx}
\usepackage{xcolor}
\usepackage{colortbl}   
\usepackage{algorithm}
\usepackage{algpseudocode} 
\usepackage[nameinlink,capitalize]{cleveref}
\hypersetup{hidelinks}
\usepackage{dsfont}
\usepackage{booktabs}

\newcommand{\catalog}{\mathcal{V}}

\newcommand{\dlat}{d}
\newcommand{\nlev}{L}
\newcommand{\csize}{K}
\newcommand{\Nrows}{N}

\newcommand{\eemb}{\bm{e}}
\newcommand{\zlat}{\bm{z}}
\newcommand{\zhat}{\hat{\bm{z}}}
\newcommand{\sid}{\bm{s}}
\newcommand{\res}{\bm{r}}
\newcommand{\cw}{\bm{c}}
\newcommand{\enc}{\pi_{\psi}}
\newcommand{\encref}{\pi_{\mathrm{ref}}}
\newcommand{\dec}{g_{\omega}}
\newcommand{\cossim}{\operatorname{cos}}
\newcommand{\KL}{\mathrm{KL}}
\newcommand{\indic}[1]{\mathds{1}\!\left[#1\right]}
\newcommand{\pmstd}[1]{{\scriptscriptstyle\,\pm#1}}

\title{
MaLaCo: Masked Latent Completion \\ for Efficient Generative Recommendation\\
}

\author{
  \makebox[\textwidth][c]{
    \begin{tabular}{cc}
      {\bf Meysam Alishahi} & {\bf Daniel Varivoda} \\
      {\bf Jayant Sachdev} & {\bf Hasan Pourmahmood-Aghababa} \\
      {\bf Kaiyi Zhang} & {\bf Yogananda Domlur Seetharama} \\
      {\bf Siddharth Pratap Singh} & {\bf Chittaranjan Tripathy}
    \end{tabular}
  } \\[10ex]
  \makebox[\textwidth][c]{Walmart Global Tech} \\
  \makebox[\textwidth][c]{Sunnyvale, CA, USA}
}

 \iclrfinalcopy

\begin{document}
\raggedbottom
\maketitle

\begin{abstract} 
Semantic-ID (SID) recommenders retrieve items by generating short discrete identifiers, but masked-diffusion decoding repeatedly processes every beam hypothesis through the full history backbone. We introduce \emph{masked latent completion} (MaLaCo), which factorizes retrieval into a  single bidirectional history-completion pass followed by trie-constrained SID  generation with a small autoregressive head. Beam-dependent computation is  therefore confined to the head. On one A100, at beam width 50, MaLaCo reduces amortized generation cost from $13.097$ to $0.526$ ms/query at batch $20$ ($24.9 \times $) and single-request latency from $24.453$ to $9.984$ ms ($2.4 \times $), despite a higher total parameter count relative to LLaDA-Rec, a leading generative retrieval baseline. Across four datasets, MaLaCo improves Recall@$k$ over LLaDA-Rec at every reported cutoff \(k\geq10\), with larger gains at deeper cutoffs. It trades Recall@1 for stronger deep recall on Industrial \& Scientific, Musical Instruments, and Video Games, while also improving Recall@1 on Arts, Crafts \& Sewing. A four-seed \(2\times2\) architecture--encoder study confirms that this depth-dependent advantage persists under either item encoder, while the stronger encoder consistently benefits MaLaCo. We further introduce a collision-aware SID construction pipeline combining balanced residual quantization, last-level deduplication, learned candidate refinement, and catalog-level assignment. Across all four catalogs, it reduces the excess-collision rate from \(18.12\%\)--\(31.04\%\) to at most \(0.0122\%\). On an item-arrival partition of Arts, the method inserts the newest quarter of the catalog without changing existing identifiers or introducing new collisions. After recommender retraining, the extended vocabulary obtains \(0.04526\) Recall@10 versus \(0.04598\) after  complete vocabulary refitting, a $1.6\%$ relative shortfall. Together, these results position MaLaCo as an efficient, high-recall candidate generator with collision-aware and stably extensible semantic identifiers.
\end{abstract}

\section{Introduction}
\label{sec:introduction}

Generative retrieval replaces catalog-wide scoring with sequence generation:
each item is assigned a semantic identifier (SID), and a model emits the next
item's identifier directly~\citep{tay2022dsi,rajput2023tiger, sid_handbook}.
Shared prefixes place related items near one another, while a catalog trie prevents
invalid outputs. This formulation is attractive for recommendation: it
compresses item identities into a small vocabulary and naturally returns a
candidate set. However, SIDs come from a quantizer fit to a fixed catalog, so new items cannot be indexed without re-training, and a consolidated pipeline carries its own serving costs.

LLaDA-Rec~\citep{shi2025lladarec}, which leads current SID and Item-ID based generation methods in recall, uses masked discrete diffusion to predict an
SID with bidirectional attention and adaptive generation order. Its beam search operates inside the denoising model: every surviving hypothesis re-enters the network at every denoising step. If $T$ is the step count and $B$ the beam width, the history backbone processes $TB$ long sequences per query. Batching improves utilization, but does not remove this arithmetic. Moreover, parallel denoising conflicts with the coarse-to-fine structure of conventional SIDs, in which later tokens refine the category established by earlier ones. As a workaround, LLaDA-Rec adopts balanced SIDs that distribute information equally across positions, sacrificing prefix interpretability, efficient prefix-based retrieval, semantic-neighbor lookup, and compatibility with autoregressive generation. We ask whether one can retain an ordered, catalog-constrained SID while making the expensive history representation independent of discrete search.

\textbf{Masked latent completion (MaLaCo)} separates history encoding from SID generation. It feeds continuous representations of the user's recent items, together with a blank slot for the next item, into a bidirectional Transformer. A single forward pass produces a contextual representation of the blank slot. A small autoregressive head then uses this representation to generate the next item's short SID. Trie-constrained beam search ensures that every generated SID corresponds to a catalog item. Importantly, beam search runs only in the small SID head, so the history encoder is evaluated just once. Moreover, because the encoded state changes only when the user's history changes, it can be cached and reused across requests with the same history.

 In MaLaCo, the continuous item representations play two roles: directly as inputs to the history encoder and to construct the SIDs predicted by the autoregressive head. In LLaDA-Rec, by contrast, the recommendation model consumes only the quantized SIDs, so the text encoder affects retrieval only through SID construction. A stronger text encoder may therefore benefit the two architectures differently. To separate these effects, we evaluate all four combinations of MaLaCo and LLaDA-Rec with sentence-T5-base and BGE-Multilingual-Gemma2 using four seeds \citep{ni2021sentencet5scalablesentenceencoders, bge_multilingual_gemma2}. Under both encoders, MaLaCo performs worse at rank~1 but increasingly better as the retrieval cutoff $k$ grows. Replacing sentence-T5 with BGE-Multilingual-Gemma2 consistently improves MaLaCo's recall, while providing no consistent benefit to LLaDA-Rec.

The SID vocabulary itself is a separate problem. Ideally the SIDs should preserve semantic structure, so that similar items share prefixes, but each catalog item should also have a unique full SID. While these objectives are related, in practice most current SID methodologies introduce some level of collision. To deal with collisions while maintaining interpretability in the SID encoding, we propose constructing the vocabulary in several steps. Balanced residual $k$-means first creates a coarse-to-fine semantic hierarchy. A last-level Sinkhorn deduplication step then reassigns the final code to remove most repeated tuples while preserving the coarser SID prefixes. A collision-aware autoencoder learns alternative SID candidates for each item, after which a confidence-ordered catalog assignment selects unclaimed candidates to resolve the remaining conflicts. The same assignment procedure also supports \emph{stable insertion}: it reserves all existing SIDs and assigns unused candidates to new items without changing existing identifiers. However, assigning a valid SID to a new item does not mean that a frozen recommendation model can retrieve it~\citep{peng2026colditems}. Our experiments therefore evaluate vocabulary extension and recommendation of new items as two separate problems. Our contributions are:

\textbf{(1) Beam-independent history encoding.} MaLaCo encodes the interaction history once and confines trie-constrained beam search to a small SID head.
At beam width $50$ on a single A100, MaLaCo requires $0.5263$ ms per query at batch size $20$, compared with $13.097$ ms for our LLaDA-Rec reproduction, a $24.9\times$ reduction in amortized cost; at batch size $1$, where nothing is amortized, the reduction is $2.4\times$ ($9.984$ against $24.453$ ms). At batch $256$ the baseline exhausts a $40$ GiB device while MaLaCo uses $599$ MiB. All of this holds even though MaLaCo has more parameters.

\textbf{(2) Controlled recall-at-depth gains.}
Across four datasets, MaLaCo improves Recall@$k$ at every reported cutoff \(k\geq10\); a four-seed \(2\times2\) architecture--encoder study confirms that its advantage increases with retrieval depth under either item encoder.

\textbf{(3) Collision-aware, extensible identifiers.}
The proposed SID construction reduces the excess-collision rate to at most \(0.0122\%\) across four catalogs. When reserving the newest quarter of items from vocabulary fitting, the method assigns SIDs to these unseen items with zero identifier churn and no newly introduced collisions.. After recommender retraining, the extended vocabulary obtains $0.04526$ Recall@10 versus $0.04598$ after full-catalog vocabulary refitting; existing-item Recall@$10$ is $0.0575$ versus $0.0580$.

\section{Related Work}
\label{sec:related}

\paragraph{Sequential and generative recommendation.}
SASRec~\citep{kang2018sasrec} models interaction sequences with causal self-attention, whereas BERT4Rec~\citep{sun2019bert4rec} predicts masked items using bidirectional context. Diffusion-based recommenders corrupt and iteratively denoise target representations or recommendation signals~\citep{li2023diffurec,du2023diffrec,yang2023dreamrec}. MaLaCo instead uses masking only as a training corruption. At inference, it completes one blank target slot with a single deterministic backbone pass.

TIGER introduced residual-quantized SIDs for sequential recommendation~\citep{rajput2023tiger}. LC-Rec and LETTER incorporate language semantics, collaborative signals, and code-diversity objectives into SID-based recommendation~\citep{zheng2024lcrec,wang2024letter}, while OneRec introduces session-wise generation~\citep{deng2025onerec}. LIGER combines generative and dense retrieval to improve ranking and cold-item recommendation~\citep{yang2025liger}. RPG replaces ordered autoregressive SIDs with long, unordered codes whose tokens are predicted in parallel~\citep{hou2025rpg}. VaLiDRec represents items with variable-length sets of native LLM tokens and ranks items from parallel token scores, avoiding autoregressive decoding and beam search~\citep{qiao2026validrec}. MaLaCo instead retains ordered, hierarchical SIDs and trie-constrained autoregressive decoding, but isolates this search from the history backbone. LLaDA-Rec provides the closest architectural baseline: both methods use bidirectional masked prediction and retrieve catalog items by generating their SIDs with beam search ~\citep{shi2025lladarec}. The difference is where SID generation occurs. LLaDA-Rec denoises masked SID tokens inside the full history backbone, so every surviving hypothesis re-enters that backbone at each denoising step. MaLaCo instead computes the continuous target state once and confines beam-dependent SID generation to a separate, smaller head.

\paragraph{Semantic-ID construction and catalog change.}
Residual-quantized autoencoders produce multi-level hierarchical discrete representations~\citep{lee2022rqvae}. Balanced assignment and diversity losses can improve the use of individual codes, but balanced code usage does not guarantee that every item receives a unique full SID. Recent work studies qualification-aware and adaptive handling of SID collisions~\citep{hu2026quasid,pan2026adasid}. Our method instead learns a per-item candidate policy with a direct collision penalty and then resolves the remaining conflicts through catalog-level assignment, where the choice of an SID for one item depends on the assignments of all other items. A recent temporal study shows that SID models can occasionally retrieve new items whose tokens and prefixes were observed during training, but struggle with unsupported SID paths~\citep{peng2026colditems}. Our catalog-growth experiment tests a related but distinct question: whether new items can be assigned SIDs without changing existing assignments and whether the fixed SID vocabulary remains usable after retraining the recommender. Because the frozen recommender assigns these unseen items almost no probability, we do not claim zero-shot retrieval.


\paragraph{Masked objectives.}
For absorbing-mask discrete diffusion, training can be expressed as weighted masked-token prediction~\citep{austin2021d3pm,sahoo2024mdlm}, and LLaDA applies this principle at language-model scale~\citep{nie2025llada}. MaLaCo uses a related masking corruption over continuous item slots, but it is not a diffusion sampler: inference uses neither a reverse diffusion schedule nor iterative denoising.

\section{Method}
\label{sec:method}

\subsection{Masked latent completion and constrained decoding}
\label{sec:malaco}

Let $x=(i_1,\ldots,i_h)$ denote a user's interaction history and
$i^+\in\catalog$ the next item. Each item $i$ has a continuous representation
$\zlat_i\in\mathbb{R}^{d}$ and an $L$-token semantic ID
$\sid_i=(s_i^1,\ldots,s_i^L)\in[K]^L$. MaLaCo separates history encoding from
SID generation:
\begin{equation}
H=f_\theta(x),\qquad
p(\sid\mid x)=p_\phi(\sid\mid H)
=\prod_{l=1}^{L}p_\phi(s^l\mid H,s^{<l}).
\label{eq:factorization}
\end{equation}
The history encoder $f_\theta$ produces $H$ once. A smaller autoregressive head
$p_\phi$ then generates the SID, so different beam hypotheses do not require
additional history-encoder passes.

\begin{figure}[t]
\centering
\includegraphics[width=\linewidth]{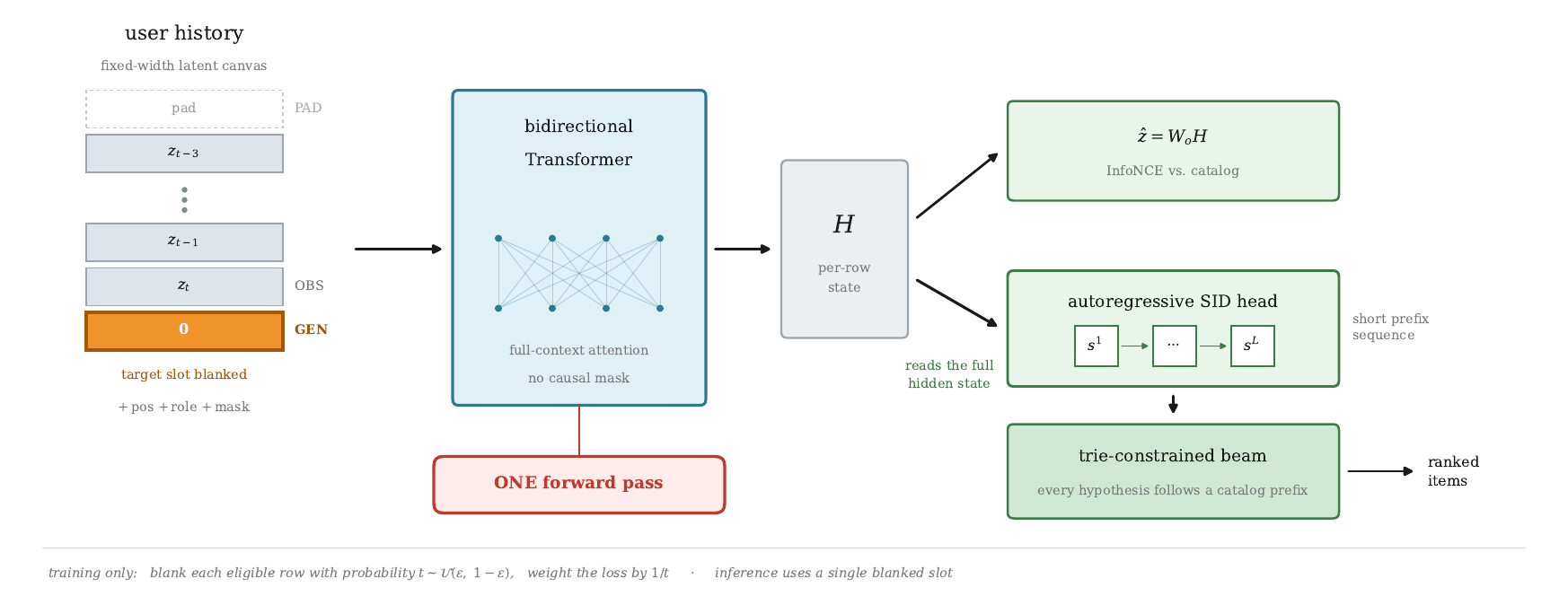}
\caption{MaLaCo encodes the continuous interaction history and one blank target position in a single bidirectional pass. The resulting target state is used by an autoregressive SID head and an auxiliary contrastive projection. Beam search runs only in the SID head and never re-enters the history encoder.}
\label{fig:architecture}
\end{figure}

\paragraph{Single-pass latent completion.}
The encoder operates on a fixed-length sequence of item positions. Each
position has one of three roles: 
$
\rho_n\in\{\textsc{obs},\textsc{gen},\textsc{pad}\}.
$
An \textsc{obs} position contains the continuous representation of an observed
item. A \textsc{gen} position represents an item that has been hidden and must
be predicted, so its input vector is set to zero. A \textsc{pad} position is
also zero but is ignored as padding. The input embedding at position $n$ is
$H_n^{(0)}
=W_z Z_n+\operatorname{pos}(n)+r(\rho_n),$
where $W_z\in\mathbb{R}^{d_{\mathrm{model}}\times d}$ projects the
$d$-dimensional item representation into the Transformer hidden space,
$\operatorname{pos}(n)$ is a positional embedding, and $r(\rho_n)$ identifies
the row's role. The role embedding is important because both \textsc{gen} and
\textsc{pad} positions use $Z_n=0$.
The use of \textsc{gen} differs between training and inference. During training, we randomly hide one or more items in the sequence. Each hidden item is changed from \textsc{obs} to \textsc{gen}, and the model is trained to recover that item from the remaining context. A training sequence may therefore contain several \textsc{gen} positions, including positions inside the history. During next-item inference, unused leading positions are marked \textsc{pad}, all positions containing real history items are marked \textsc{obs}, and exactly one \textsc{gen} position is placed at the end. The bidirectional Transformer processes the sequence once, and the output at this final position becomes the target state $H$. Because the inference-time \textsc{gen} position is last, it cannot attend to any future interaction. The SID head uses $H$ to generate the next item's SID.

\paragraph{Masked training.}
During training, we mask a random subset of observed item positions. For each
example, we sample a masking rate
$t\sim\mathcal{U}(\varepsilon,1-\varepsilon)$ and independently mask each
eligible position with probability $t$. We ensure that at least one position
is masked. On Scientific this hides on average $4.4$ of the $8.5$ eligible
positions per window (median $50\%$ of the history), and in $43\%$ of examples
the final item stays visible so that only interior positions are recovered.
Let $\mathcal M$ denote the masked positions and $\mathcal E$ all
eligible positions.
The masking pattern is resampled each epoch, so a history is not deterministically paired with the same fixed completion target throughout training. \Cref{app:maskingcontrol} isolates this
corruption against an otherwise identical arm that hides only the final item.

\paragraph{Training losses.}
For each masked position $n$, the encoder produces a hidden state $H_n$. We train this state with two objectives. First, a learned projection $W_o\in\mathbb{R}^{d\times d_{\mathrm{model}}}$ maps $H_n$ back into the $d$-dimensional item-latent space:
$\zhat_n=W_oH_n.$ The InfoNCE loss encourages $\zhat_n$ to be similar to the true latent $\zlat_n^+$ of the masked item and dissimilar to sampled catalog negatives:
\begin{equation}
\mathcal L_{\mathrm{InfoNCE}}
=-\log\frac{\exp(\cossim(\zhat_n,\zlat_n^+)/\tau)}
{\exp(\cossim(\zhat_n,\zlat_n^+)/\tau)+
\sum_{\zlat^-\in\mathcal N}
\exp(\cossim(\zhat_n,\zlat^-)/\tau)}.
\label{eq:infonce}
\end{equation}
Second, the autoregressive SID head reads the full hidden state $H_n$ and is trained to generate the masked item's SID with loss 
$\mathcal L_{\mathrm{SID}}
=\sum_{l=1}^{L}\mathrm{CE}\left(
p_\phi(\cdot\mid H_n,s^{<l}),s^l\right).$
The loss for position $n$ is
$\ell_n=\mathcal L_{\mathrm{InfoNCE}}+\mathcal L_{\mathrm{SID}}.$
The projection $W_o$ is used only to provide auxiliary contrastive supervision
during training. It is not used by the SID head and does not score or rerank
items at inference. The full masking loss is
$\mathcal L_{\mathrm{mask}}
=\frac{1}{|\mathcal E|}
\sum_{n\in\mathcal M}\frac{1}{t}\ell_n.$
The factor $1/t$ prevents examples with high masking rates from receiving more
weight simply because they contain more masked positions. Because we force
every example to contain at least one mask, we use this factor as a practical
reweighting rather than claim that it is exactly unbiased.

The SID head is a causal Transformer that takes the projected history state $W_hH$, a \textsc{bos} token, and the previously generated SID tokens as input. It shares input embeddings across levels but uses a separate output classifier at each level. During beam search, a catalog trie masks any token that would create an invalid SID prefix. Complete SIDs are ranked by their summed token log-probabilities,
$\operatorname{score}(i)=\sum_{l=1}^{L}
\log p_\phi(s_i^l\mid H,s_i^{<l}).$
The contrastive projection is not used for ranking. 
All Recall@$k$ and NDCG@$k$ metrics are item-level: each generated SID is resolved through a fixed SID-to-item mapping, with collisions broken by the tokenizer's fixed random construction order (\cref{sec:limitations}).


\paragraph{Inference cost.}
\label{sec:complexity}
Let $\mathcal C(D,S,d)=\Theta(D(Sd^2+S^2d))$ denote the cost of a Transformer with $D$ layers, sequence length $S$, and hidden width $d$. With $T$ denoising steps and beam width $B$, the costs of LLaDA-Rec and MaLaCo are
\begin{equation}
\mathcal C_{\mathrm{LLaDA}}
=TB\times \mathcal C(D_b,S_b,d_b),
\qquad
\mathcal C_{\mathrm{MaLaCo}}
=\mathcal C(D_m,S_m,d_m)
+\sum_{l=1}^{L}B_l\mathcal C(D_h,l+1,d_h),
\label{eq:cost}
\end{equation}
where $B_l\leq B$ is the number of active beams at level $l$. In LLaDA-Rec, beam width multiplies the cost of the full history backbone. In MaLaCo, the history is encoded once, and beam width affects only the short SID-head sequences. The actual speedup depends on the hardware and implementation.

\subsection{Collision-aware SID construction}
\label{sec:sid}

A frozen item encoder maps each item's title, description, and category metadata to $\eemb_i$. We center these embeddings, keep the leading $d$ principal components, and whiten them to obtain $\zlat_i$. We then construct the SID table in four stages. Full objectives and pseudocode are given in \cref{app:sidmethod}.

\paragraph{1. Semantic warm start.}
Balanced residual $k$-means learns $K$ centroids at each SID level. Starting with $\res_i^1=\zlat_i$, level $l$ assigns code $s_i^l$ using entropy-regularized Sinkhorn transport over the distances to ${\cw_k^l}*{k=1}^{K}$. It then updates the residual as $\res_i^{l+1}=\res_i^l-\cw*{s_i^l}^l$. This produces a balanced, coarse-to-fine semantic hierarchy, but different items may still receive the same full SID.

\paragraph{2. Last-level deduplication.}
The warm start leaves a fifth to a third of each catalog sharing a full SID, so we resolve the locally fixable conflicts before learning anything. Each group of items that share a SID is re-quantized as its own population: the last code is re-assigned by the same Sinkhorn transport, now applied within the group so that the balance constraint spreads its members across distinct codewords, while levels $1,\dots,\nlev-1$ are kept at their $\arg\min$ codes. Repeating this until no group remains, or a round budget is spent, removes most of the collision (\cref{tab:sidcompact}). Because only the last code can change, the coarse partition is untouched by construction, and level-$0$ statistics are identical before and after. What survives is the conflict that no local re-assignment can fix, which is what the next two stages address.

\paragraph{3. Collision-directed candidate policy.}
An autoregressive encoder $\pi_\psi(\sid\mid\zlat)$ proposes SIDs, and a decoder $g_\omega(\sid)$ reconstructs the item latent. The models first learn to reproduce the warm-start codes and reconstruct the latent. They are then refined with REINFORCE using the reward
$R(\sid,\zlat)=\cossim(\zlat,g_\omega(\sid))
-\lambda_{\mathrm{col}}\indic{\sid\text{ is already claimed}},$
together with level-wise KL regularization toward the warm-up policy. A catalog-wide claim table identifies SIDs already assigned to other items. This stage improves the candidates proposed for each item, but it cannot guarantee a one-to-one assignment across the catalog.

\paragraph{4. Catalog assignment.}
Beam search produces $W$ SID candidates and their log-probabilities for each item. We process items in decreasing order of the margin between their two highest-scoring candidates and assign each item its highest-ranked unclaimed SID. If all $W$ candidates are already occupied, we keep the top candidate, which may leave a residual collision. The method is therefore a deterministic catalog-level heuristic rather than a guarantee of injectivity. When the catalog grows, we reserve all existing SIDs and apply the assignment only to new items. This prevents existing identifiers from changing; the absence of new collisions is an empirical result at the tested candidate widths, not a general guarantee.

\section{Experiments}
\label{sec:experiments}

We organize the evaluation around four questions: (Q1) How does separating history encoding from SID decoding affect recommendation quality at different ranking depths? (Q2) Are the observed differences caused solely by the model architecture, the item encoder, or an interaction? (Q3) Does moving beam search to the small SID head reduce measured inference latency? (Q4) Does collision-aware SID construction preserve semantics, approach injectivity, and support stable catalog growth?

\paragraph{Protocol.}
\label{sec:protocol}

We use four categories from the public 2023 product-review benchmark introduced by \citet{hou2024reviewbenchmark} (hereafter, \emph{Review-2023}): Industrial \& Scientific (50,985 users and 25,848 items), Musical Instruments (57,439; 24,587), Video Games (94,762; 25,612), and Arts, Crafts \& Sewing (197,286; 89,958). We follow LLaDA-Rec's procedures for preprocessing and data splits. All four categories are used for the head-to-head MaLaCo--LLaDA-Rec recommendation comparison. The Scientific, Musical Instruments, and Video Games datasets additionally receive the full baseline comparison, while Arts, Crafts \& Sewing is also used for the catalog-growth study. We reserve each user's final interaction as the test targets, the penultimate interaction as the validation set, and earlier interactions form the training history. Evaluation is full--catalog, using Recall@$k$ and NDCG@$k$. Unless explicitly noted, MaLaCo and reproduced baselines report means and standard deviations over seeds 2024--2027, select by validation performance, and use a trie-constrained beam of width $50$. Tokenizers are fixed across model seeds. 

Item text is encoded with BGE-Multilingual-Gemma2~\citep{bge_multilingual_gemma2}, giving 3,584-dimensional vectors that we reduce and PCA-whiten to $d=128$. Each item then receives a semantic ID of $L=3$ codes drawn from codebooks of size $K=256$. MaLaCo reads a fixed window of $N=20$ history rows. Its backbone is a Transformer of width $256$ with four heads and $4\times$ feed-forward expansion; validation selects two layers for Scientific, Instrument and Arts, and four for Game. The SID head is four layers at the same width. Training uses a global batch of $1{,}024$ and an InfoNCE loss with $250$ popularity-sampled negatives at temperature $\tau=0.07$. Decoding uses a trie-constrained beam of width $50$.
\Cref{app:reproducibility} lists the remaining optimization and tokenizer settings.

LLaDA-Rec is reproduced from the authors' public implementation with the released category-specific hyperparameters, except that the available reproduction uses
one GPU and global batch $1024$ rather than the released two-GPU launch. The seed-2024 Scientific run reproduces the published Recall@10 exactly; the four-seed means are reported below. SASRec, RPG, BERT4Rec are retrained under the same split and full-catalog evaluation.

LC-Rec values are quoted from prior work and therefore carry no local uncertainty estimate or matched latency measurement. LLaDA-Rec is the strongest baseline at Recall@$10$ on all three main datasets; therefore, Table~\ref{tab:quality} presents the controlled MaLaCo--LLaDA-Rec comparison, while Appendix~\ref{app:fullresults} reports the full baseline results.
LIGER is not tabulated because its reported experiments use the earlier Beauty, Sports and Toys categories, so no protocol-matched number exists. VaLiDRec, QuaSID and AdaSID report neither results on these categories nor runnable implementations we could match to this protocol \cite{qiao2026validrec, hu2026quasid, pan2026adasid}. We therefore cannot say how MaLaCo compares to these methods.


%
%
\begin{table}[t]
\caption{Head-to-head recommendation quality (four-seed mean $\pm$ std).  
Full baselines in \cref{tab:fullmain}.
}
\label{tab:quality}
\centering
\scriptsize
\setlength{\tabcolsep}{3.5pt}
\begin{tabular}{llllll}
\toprule
Dataset & Method & R@1 & R@10 & R@50 & N@10 \\
\midrule
\multirow{3}{*}{Scientific} 
& RPG & $0.0083{\pm}.0006$ & $0.0407{\pm}.0006$ & $0.0965{\pm}.0008$ & $0.0220{\pm}.0005$ \\ 
& LLaDA-Rec & $\mathbf{0.0097}{\pm}.0004$ & $0.0466{\pm}.0010$ & $0.1081{\pm}.0012$ & $0.0253{\pm}.0005$ \\
& \textbf{MaLaCo} & $0.0089{\pm}.0004$ & $\mathbf{0.0499}{\pm}.0011$ & $\mathbf{0.1173}{\pm}.0018$ & $\mathbf{0.0261}{\pm}.0008$ \\
\midrule
\multirow{3}{*}{Instrument} & RPG & $0.0118{\pm}.0003$ & $0.0567{\pm}.0006$ & $0.1310{\pm}.0007$ & $0.0308{\pm}.0004$ \\
& LLaDA-Rec & $\mathbf{0.0122}{\pm}.0002$ & $0.0615{\pm}.0009$ & $0.1420{\pm}.0010$ & $\mathbf{0.0330}{\pm}.0004$ \\
 & \textbf{MaLaCo} & $0.0111{\pm}.0002$ & $\mathbf{0.0621}{\pm}.0008$ & $\mathbf{0.1467}{\pm}.0012$ & $0.0325{\pm}.0003$ \\
\midrule
\multirow{3}{*}{Game} & RPG & $\mathbf{0.0209}{\pm}.0003$ & $0.0925{\pm}.0002$ & $0.2097{\pm}.0005$ & $\mathbf{0.0513}{\pm}.0003$ \\
& LLaDA-Rec & $\mathbf{0.0198}{\pm}.0003$ & $0.0939{\pm}.0001$ & $0.2122{\pm}.0010$ & $\mathbf{0.0512}{\pm}.0002$ \\
 & \textbf{MaLaCo} & $0.0163{\pm}.0004$ & $\mathbf{0.0951}{\pm}.0004$ & $\mathbf{0.2244}{\pm}.0008$ & $0.0494{\pm}.0001$ \\
\midrule
\multirow{3}{*}{Arts} & RPG & $\mathbf{0.0097}{\pm}.0001$ & $0.0416{\pm}.0002$ & $0.0910{\pm}.0003$ & $0.0233{\pm}.0001$ \\
& LLaDA-Rec & $0.0081{\pm}.0001$ & $0.0433{\pm}.0001$ & $0.0986{\pm}.0012$ & $0.0229{\pm} .0004$ \\
 & \textbf{MaLaCo} & $0.0085{\pm}.0001$ & $\mathbf{0.0460{\pm}}.0002$ & $\mathbf{0.1089{\pm}}.0010$ & $\mathbf{0.0243{\pm}}.0001$ \\
\bottomrule
\end{tabular}
\end{table}

\paragraph{Q1: Recommendation Quality at Depth}  \Cref{tab:quality} gives the closest head-to-head, showing MaLaCo against our reproduction of LLaDA-Rec, run with the same seeds. The performance depends on the retrieval depth. On Scientific, Instrument and Game, MaLaCo is behind at rank~$1$: Recall@$1$ drops by $0.0008$, $0.0011$, and $0.0035$, respectively; on Game,
the deficit extends to Recall@$5$ ($-0.0013$). By Recall@$10$, the gap has moved in MaLaCo's favour ($+0.0033$, $+0.0006$, and $+0.0012$), and at Recall@$50$ MaLaCo leads by $+0.0092$, $+0.0047$, and $+0.0122$.
Arts, the largest catalog we use ($89{,}958$ items), does not show the rank-$1$ deficit at all. MaLaCo leads at every cutoff, by $+0.0004$ at Recall@$1$ and $+0.0103$ at Recall@$50$. Thus, across datasets, its relative advantage increases with $k$.

NDCG shows the same trade-off from a different angle. Because NDCG weights the top of the list, the rank-1 deficit carries further: MaLaCo leads on Scientific at every cutoff, trails on Instrument and on Game through NDCG@20, and moves ahead only at NDCG@50. While we cannot describe the model as uniformly better, it provides strong, low-cost, candidate generation when recall at depth is what matters.  

Appendix~\ref{tab:fullmain} adds reproduced SASRec, RPG, BERT4Rec results and quoted LC-Rec results on the four main datasets. MaLaCo outperforms all of these methods at
Recall@$10$ on the datasets. These models are not matched for parameter count or optimization budget, so they place the method in context but do not isolate the proposed factorization. 


\paragraph{Q2: Encoder Quality and Architecture Interaction.}
Because the main comparison changes both architecture and item encoder, we cross each architecture with sentence-T5-base and BGE-Multilingual-Gemma2 on Scientific and Instruments, holding dimensions, seeds, and architecture-specific hyperparameters fixed.

\Cref{tab:factorial_full_merged} supports two conclusions. supports two conclusions. First, in all four architecture--encoder cells, MaLaCo begins behind at rank~1 and its relative performance improves monotonically with $k$, ending ahead at Recall@50. Gemma2 shifts the crossover earlier, particularly on Musical Instruments, where it moves from Recall@50 under sentence-T5 to Recall@10 under Gemma2. Second, Gemma2 improves MaLaCo at every reported cutoff, increasing Recall@10/50 by $+0.00265/+0.00581$ on Scientific and $+0.00158/+0.00338$ on Musical Instruments, while changing LLaDA-Rec only marginally. This asymmetry is consistent across both datasets, although two datasets are insufficient to establish that discrete-only models generally cannot exploit stronger encoders.

\begin{table*}[t]
\caption{Encoder $\times$ architecture factorial across two datasets.
MaLaCo / Gemma2 is our main model.} 
\label{tab:factorial_full_merged}
\centering
\scriptsize
\setlength{\tabcolsep}{3pt}
\resizebox{\textwidth}{!}{%
\begin{tabular}{lllrrrrrrrrr}
\toprule
Dataset & Architecture & Encoder & R@1 & R@5 & R@10 & R@20 & R@50 & N@5 & N@10 & N@20 & N@50 \\
\midrule
\multirow{4}{*}{Scientific}
 & \multirow{2}{*}{LLaDA-Rec} & sentence-T5 & $\mathbf{.00969}{\pm}.0004$ & $.03020{\pm}.0009$ & $.04663{\pm}.0010$ & $.06961{\pm}.0008$ & $.10809{\pm}.0012$ & $.02000{\pm}.0005$ & $.02528{\pm}.0005$ & $.03107{\pm}.0005$ & $.03870{\pm}.0004$ \\
 & & \textbf{Gemma2} & $.00929{\pm}.0004$ & $.03008{\pm}.0006$ & $.04666{\pm}.0010$ & $.06896{\pm}.0004$ & $.10719{\pm}.0009$ & $.01972{\pm}.0005$ & $.02505{\pm}.0006$ & $.03066{\pm}.0004$ & $.03824{\pm}.0006$ \\
\cmidrule(lr){2-12}
 & \multirow{2}{*}{MaLaCo} & sentence-T5 & $.00846{\pm}.0004$ & $.02994{\pm}.0006$ & $.04727{\pm}.0011$ & $.07154{\pm}.0012$ & $.11154{\pm}.0015$ & $.01924{\pm}.0005$ & $.02480{\pm}.0006$ & $.03090{\pm}.0006$ & $.03885{\pm}.0008$ \\
 & & \textbf{Gemma2} & $.00885{\pm}.0004$ & $\mathbf{.03139}{\pm}.0013$ & $\mathbf{.04993}{\pm}.0011$ & $\mathbf{.07504}{\pm}.0019$ & $\mathbf{.11735}{\pm}.0018$ & $\mathbf{.02011}{\pm}.0009$ & $\mathbf{.02607}{\pm}.0008$ & $\mathbf{.03238}{\pm}.0011$ & $\mathbf{.04077}{\pm}.0010$ \\
\midrule
\multirow{4}{*}{Musical Instr.}
 & \multirow{2}{*}{LLaDA-Rec} & sentence-T5 & $.01218{\pm}.0002$ & $.03968{\pm}.0006$ & $.06147{\pm}.0009$ & $.09087{\pm}.0009$ & $.14198{\pm}.0010$ & $.02603{\pm}.0003$ & $.03304{\pm}.0004$ & $.04043{\pm}.0004$ & $.05056{\pm}.0004$ \\
& & Gemma2 & $\mathbf{.01278}{\pm}.0003$ & $\mathbf{.03997}{\pm}.0006$ & $.06133{\pm}.0007$ & $.09135{\pm}.0007$ & $.14191{\pm}.0004$ & $\mathbf{.02648}{\pm}.0003$ & $\mathbf{.03334}{\pm}.0002$ & $\mathbf{.04089}{\pm}.0003$ & $.05091{\pm}.0003$ \\
\cmidrule(lr){2-12}
 & \multirow{2}{*}{MaLaCo} & sentence-T5 & $.01077{\pm}.0004$ & $.03828{\pm}.0006$ & $.06050{\pm}.0009$ & $.09070{\pm}.0012$ & $.14336{\pm}.0009$ & $.02456{\pm}.0003$ & $.03171{\pm}.0004$ & $.03930{\pm}.0005$ & $.04973{\pm}.0005$ \\
 & & \textbf{Gemma2} & $.01107{\pm}.0002$ & $.03913{\pm}.0005$ & $\mathbf{.06208}{\pm}.0008$ & $\mathbf{.09316}{\pm}.0008$ & $\mathbf{.14674}{\pm}.0012$ & $.02512{\pm}.0002$ & $.03249{\pm}.0003$ & $.04031{\pm}.0003$ & $\mathbf{.05094}{\pm}.0003$ \\
\bottomrule
\end{tabular}%
}
\end{table*}

\paragraph{Q3: Effect of Factorization on Generation Cost}
\Cref{tab:efficiencycompact} shows that factorization cuts generation cost by $\mathbf{2.4\times}$ online and $\mathbf{24.9\times}$ at batch 20 and where that cost goes. We count work in \emph{position-evaluations}: one token position processed by one Transformer forward pass, without key--value caching. LLaDA-Rec rocesses each of 50 beam hypotheses through its backbone each of four denoising steps, totaling $16{,}800$ position-evaluations; MaLaCo encodes the 20-row history once and confines beam search to the SID head, totalling $352$, roughly $47 \times$ less work per query.

Measured latency falls from $13.097$ to $0.526$ ms per query amortized over a
batch of $20$, with the advantage increasing with batch size because MaLaCo amortizes history encoding while LLaDA-Rec repeatedly re-encodes each hypothesis. Peak memory shows the same pattern: at batch $128$ LLaDA-Rec holds $18.7$\,GiB versus MaLaCo's
$326$\,MiB, and at batch $256$ it exhausts the $40$\,GiB device entirely while
MaLaCo uses $599$\,MiB. This is not explained by model size or baseline quality: MaLaCo is larger ($6.19$M versus $4.75$M parameters), and the baseline checkpoint reproduces published Scientific Recall@$10$. 

To control for codebase differences, we rerun our backbone using the baseline’s decoding pattern—one forward pass per hypothesis per denoising step, while holding weights, device, and precision fixed. MaLaCo is $3.26\times$ faster at batch $20$ and up to $7.43\times$ faster at batch $256$, but slightly slower at batch 1 ($0.91\times$), showing that the matched benefit is throughput rather than single request latency. The larger $24.9\times$ end-to-end difference at batch $20$ also reflects LLaDA-Rec's deeper backbone, longer sequence, and implementation. \Cref{app:latency} reports the complete sweep, measurement protocol, peak-memory results, and throughput figures.

\begin{table}[t]
\caption{Generation cost per query on Scientific, beam $50$, 
one A100-SXM4-40GB, both systems timed on the same device with synchronized calls.
The batch-$20$ column is amortized throughput; batch $1$ is single-request latency.}
\label{tab:efficiencycompact}
\centering
\scriptsize
\setlength{\tabcolsep}{4pt}
\begin{minipage}[t]{0.53\linewidth}
\centering
\begin{tabular}{lrr}
\toprule
\emph{Cost structure} & LLaDA-Rec & MaLaCo \\
\midrule
Backbone layers / width & $4/256$ & $2/256$ \\
History positions       & $84$ & $20$ \\
Backbone passes/query   & $200$ & $\mathbf{1}$ \\
Backbone position-evals & $16{,}800$ & $\mathbf{20}$ \\
Head position-evals     & --- & $352$ \\
Parameters              & $4.75$M & $6.19$M \\
\bottomrule
\end{tabular}
\end{minipage}%
\hfill
\begin{minipage}[t]{0.45\linewidth}
\centering
\begin{tabular}{lrr}
\toprule
\emph{Measured cost} & LLaDA-Rec & MaLaCo \\
\midrule
ms / query, batch $20$ & $13.097$ & $\mathbf{0.526}$ \\
\quad relative        & $1.0\times$ & $\mathbf{1/24.9}$ \\
ms / query, batch $1$  & $24.453$ & $\mathbf{9.984}$ \\
\quad relative        & $1.0\times$ & $\mathbf{1/2.4}$ \\
Peak MiB, batch $20$  & $3{,}013$ & $\mathbf{92}$ \\
Peak MiB, batch $128$ & $19{,}131$ & $\mathbf{326}$ \\
Batch $256$           & OOM & $599$ MiB \\
Matched-decoder control & --- & $1/3.26$ \\
\bottomrule
\end{tabular}
\end{minipage}
\end{table}

\paragraph{Q4: Collision-Aware Naming with Stable Catalog Insertion.}


\begin{table}[t]
\caption{What each construction stage costs and buys, Scientific (more in \cref{app:sidmetrics}).  }
\label{tab:sidcompact}
\centering
\scriptsize
\setlength{\tabcolsep}{4.5pt}
\begin{tabular}{lrrrr}
\toprule
Output vocabulary & Excess coll. & $c_0$ dept.\ pur. & $(c_0c_1)$ leaf pur. & $U(\text{dept}\mid c_0)$ \\
\midrule
RQ-VAE $+$ Sinkhorn, last level      & $0.3095\%$ & $0.805$ & $\mathbf{0.899}$ & $0.784$ \\
\midrule
Balanced residual $k$-means          & $25.5455\%$ & $\mathbf{0.842}$ & $0.835$ & $\mathbf{0.819}$ \\
\quad $+$ Sinkhorn dedup, last level & $0.6809\%$ & $\mathbf{0.842}$ & $0.835$ & $\mathbf{0.819}$ \\
\quad $+$ SID-AE $+$ beam (\textbf{ours}) & $\mathbf{0.0039\%}$ & $0.841$ & $0.835$ & $0.818$ \\
\bottomrule
\end{tabular}
\end{table}



\begin{table}[t]
\caption{What does the output vocabulary contribute? Scientific; only the semantic-ID table changes.}
\label{tab:vocabcompact}
\centering
\scriptsize
\setlength{\tabcolsep}{5pt}
\begin{tabular}{lrrr}
\toprule
Output vocabulary & Excess collision & R@10 & N@10 \\
\midrule
Direct catalog softmax                    & --- & $.0412{\pm}.0006$ & $.0214{\pm}.0004$ \\
Random injective SIDs                     & $\mathbf{0.000\%}$ & $.0426{\pm}.0006$ & $.0222{\pm}.0005$ \\
RQ-VAE $+$ Sinkhorn, \emph{all} levels    & $0.058\%$ & $.0455{\pm}.0004$ & $.0238{\pm}.0001$ \\
RQ-VAE $+$ Sinkhorn, last level           & $0.310\%$ & $.0481{\pm}.0008$ & $.0251{\pm}.0005$ \\
\midrule
Ours (bal.\ $k$-means $+$ dedup $+$ SID-AE $+$ deconfl.)       & $0.004\%$ & $\mathbf{.0499{\pm}.0011}$ & $\mathbf{.0261{\pm}.0008}$ \\
\bottomrule
\end{tabular}
\end{table}

Each stage of our SID-assignment pipeline addresses a different
collision scale. Across the four catalogs,
balanced $k$-means alone leaves $18$--$31\%$ of items sharing a tuple,
deduplication brings that to $0.56$--$1.56\%$, and the autoencoder with catalog
assignment brings it to at most $0.0122\%$. Instrument becomes exactly injective and the other three are
near-injective (11 collisions in Arts, 1 in Scientific, and 2 in Game) . \Cref{tab:sidcascadeall} gives the full
cascade and shows that the refinement stage edits the level-$0$ code for at
most $0.3\%$ of items on any dataset.

\cref{tab:sidcompact} shows the semantic cost of injectivity. Last-level Sinkhorn on the published RQ-VAE recipe leaves
$0.3095\%$ excess collision, $79\times$ ours, and its first code carries less
of the department label ($U=0.784$ versus $0.818$), although its
two-code leaf prefix ($0.899$ versus $0.835$) is purer. Within our own cascade, level-$0$ department purity remains approximately $0.840$  while collision falls by four orders of magnitude against a $0.140$
majority-class baseline. Balancing every level removes more collision than last-level
balancing alone ($0.2515\%$ versus $0.6809\%$), however it collapses the hierarchy,
with $c_0$ purity falling to $0.621$ and $U$ to $0.482$ (\cref{tab:sidcompactcontrol}). Our full cascade
reaches $0.0039\%$ without this cost. Purity and $U$ are descriptive probes
against metadata labels the model never optimizes and never retrieves against;
\cref{tab:purityall} reports for all four datasets.

Collision reduction alone does not establish recommendation utility. \Cref{tab:vocabcompact} holds the Scientific backbone, capacity, and seeds fixed, changing only the identifier table, now at the champion's own batch size ($1024$). Random injective codes are perfectly injective, achieving Recall@10 of $.0426$, close to a direct catalog softmax ($.0412$), despite being more unique than our vocabulary’s $0.004\%$ excess collision. Thus uniqueness alone contributes little; semantic organization matters. Last-level Sinkhorn balancing on an RQ-VAE warm start reaches $.0481$, while our near-injective vocabulary performs best, reaching $.0499\pm.0011$ Recall@$10$.

\begin{table}[t]
\caption{Catalog growth on Arts. The vocabulary is fitted on the oldest
$75\%$ of items.}
\label{tab:growthcompact}
\centering
\scriptsize
\setlength{\tabcolsep}{4pt}
\begin{tabular}{llrrr}
\toprule
Model & Vocabulary & New R@10 & Existing R@10 & Overall R@10 \\
\midrule
Frozen       & extended & $.0000$ & $.0579{\pm}.0004$ & $.04305{\pm}.00027$ \\
Head adapted & extended & $.0105{\pm}.0004$ & $.0491{\pm}.0004$ & $.03921{\pm}.00035$ \\
Retrained    & extended & $.0098 {\pm}.0003$  & $.0575 {\pm}.0007$ & $.04526 {\pm}.00057$ \\
Retrained    & refitted & $.0110{\pm}.0003$ & $.0580{\pm}.0002$ & $.04598{\pm}.00023$ \\
\bottomrule
\end{tabular}
\end{table}

For catalog growth, we fit the complete naming pipeline on the oldest
$67{,}468$ (75\%) Arts items and reserve their SIDs while assigning the newest
$22{,}490$. Candidate width $W\ge64$ covers every new item, introduces no new
collision at any width, and leaves every existing identifier byte-identical.
Of new items, $78.1\%$ share their first code with their nearest existing latent
neighbor (chance $0.83\%$). Despite stable semantic placement, the frozen model obtains zero new-item Recall@10, matching random unoccupied codes. Adapting only the SID head, at the
largest prespecified sweep, recovers new-item Recall@10 to $95\%$ of the refit-and-retrain upper bound,
confirming that the codes are reachable and the limitation is in the training signal.
However existing-item recall decays monotonically with adaptation, and pooled recall
never exceeds the frozen baseline. With the
recommender frozen, the extended vocabulary reaches $0.04305\pm0.00027$
overall Recall@10, versus $0.04598\pm0.00023$ for the champion refitted and retrained on the full data, with the gap reflecting the missing
training signal. The existing-item slice differs by only $-0.26\%$
($0.05788$ versus $0.05803$), the previous frozen model deficit falling almost entirely ($96\%$) on
items excluded from its initial training corpus.
Retraining the recommender on the full data while keeping the frozen vocabulary
closes most of the overall gap, reaching $0.04526\pm0.00057$ overall Recall@10, a 1.6\% relative shortfall, with the residual concentrated among
the new items ($-11.0\%$) rather than the existing ones ($-0.9\%$). Thus, on this
partition, the frozen vocabulary is backward-compatible for the
items it was fitted on.
\Cref{app:growth} specifies the catalog split, states which rows each arm
trains on, and reports the leakage checks separating the frozen, head-adapted
and retrained regimes.
\section{Limitations and Conclusion}
\label{sec:limitations}

\paragraph{Experimental scope.}
Evidence covers four categories from one benchmark; the encoder factorial uses
two and catalog growth one. All reported uncertainties are standard deviations over four seeds and
should be interpreted descriptively. MaLaCo trails at Recall@1 on the three main datasets, and its NDCG disadvantage persists through NDCG@20 on Instruments and Games, although it leads at every cutoff on Arts. Latency was measured on one A100 at a fixed beam width and remains implementation-dependent; the matched comparison shows a throughput advantage at larger batches. No matched comparison with recent parallel or token-set SID models is available, and labeled appendix screens are single-seed.

\paragraph{Vocabulary scope.}
Catalog assignment does not guarantee injectivity when every candidate for an
item is occupied; one excess Scientific item and two excess Game items remain.
The evaluation-time random mapping is not a principled production tie-breaker, so fully injective fallback is required before claiming unique
item naming. The growth experiment establishes no-churn assignment on one
item-arrival partition, not universal support for catalog evolution, and new
items are
also systematically rarer. A popularity-matched split is needed to isolate
temporal novelty from long-tail difficulty.
That experiment also orders items by first interaction while retaining the
benchmark's per-user leave-one-out assignment, so it tests vocabulary
persistence under catalog aging rather than a deployment simulation with a
single global time cutoff. A fully chronological evaluation, in which
vocabulary fitting, recommender training, adaptation and testing occupy
disjoint intervals, remains future work.

\paragraph{Conclusion.}
MaLaCo encodes history once and confines SID search to a small head, reducing
measured latency while preserving recall at depth. The encoder study shows
that architecture mediates how item representations affect retrieval.
Collision-aware assignment enables stable extension, but naming alone cannot
make a frozen decoder retrieve new items. MaLaCo is therefore a practical
candidate generator; top-rank quality and large-catalog validation remain
open.

\clearpage

\subsubsection*{AI use statement}
Generative AI tools were used for language editing and code-development assistance. The authors reviewed all generated text and code and independently verified the reported experimental outputs. The authors take responsibility for the complete manuscript.

\subsubsection*{Ethics statement}
This study uses public product-interaction data and does not involve human-subject experimentation. Recommendation systems may amplify popularity bias and feedback loops; our offline experiments do not establish fairness, privacy, robustness, or deployment readiness. Deployment would require dedicated evaluation and safeguards.

\subsubsection*{Reproducibility statement.} 
Institutional policy prevents us from releasing source code, checkpoints or
intermediate artifacts, which is a genuine limitation of this submission. To
compensate, \cref{app:reproducibility} specifies the method, the data and
splits, the full semantic-ID construction recipe, every architecture and
optimization hyperparameter, the checkpoint-selection rule, the decoding
settings and the seeds, each read directly from the configuration file of the
corresponding run. The datasets and their preprocessing are public, and the
primary baseline is the authors' released implementation run with its published
settings, so the item representations, the evaluation protocol and the baseline
can be reproduced exactly; the model and tokenizer must be reimplemented from
the appendix.


\appendix
%
%
\section{Reproducibility and Complete Method Details}
\label{app:reproducibility}

Institutional policy prevents us from releasing source code, checkpoints or intermediate artifacts. We therefore aim to make the method reimplementable
from this appendix alone. Two components are already public and need not be reimplemented. The datasets and their preprocessing come from the public 2023 product-review benchmark,
and the primary baseline is the authors' released implementation, run with
their published category-specific settings. A reader can therefore rebuild the
item representations, the evaluation protocol and the baseline exactly, and the
remaining work is the model and tokenizer specified here. We consider the absence of a code release a genuine limitation and note it in
\cref{sec:limitations}.

\paragraph{Data and splits.} 
Four categories of the public 2023 product-review benchmark, using the
baseline's preprocessing and $5$-core filtering. Sequences are built per user
in timestamp order: the last interaction is reserved for the test set, the penultimate interaction is for
validation, and the remainder forms the training history. Evaluation is
full-catalog with one relevant item per query, and all Recall@$k$ and NDCG@$k$ metrics are computed over catalog items rather than SIDs. Beam outputs are converted through the tokenizer's fixed SID-to-item mapping. If multiple item share an SID, the mapping retains the item selected by tokenizer's random construction order; no target aware, popularity-based, or learned tie-breaking rule is applied. The mapping is fixed across all 4 seeds. 

\begin{table}[h]
  \centering
  \small
  \setlength{\tabcolsep}{5pt}
  \caption{Dataset scale and sparsity. Test rows equal the number of users,
  since the split is leave-one-out.}
  \label{tab:reprodata}
  \begin{tabular}{lrrrrr}
    \toprule
    \textbf{Dataset} & \textbf{Users} & \textbf{Items} & \textbf{Interactions} & \textbf{Mean len.} & \textbf{Sparsity} \\
    \midrule
    Scientific & $50{,}985$  & $25{,}848$ & $412{,}947$     & $8.1$   & $99.9687\%$ \\
    Instrument & $57{,}439$  & $24{,}587$ & $511{,}836$     & $8.9$   & $99.9638\%$ \\
    Game       & $94{,}762$  & $25{,}612$ & $814{,}586$     & $8.6$   & $99.9664\%$ \\
    Arts       & $197{,}286$ & $89{,}958$ & $1{,}786{,}437$ & $9.1$   & $99.9899\%$ \\
    \bottomrule
  \end{tabular}
\end{table}

All four categories are extremely sparse. Arts is the sparsest by a factor of
three in density ($0.0101\%$ against $0.0313$--$0.0362\%$) as well as the
largest, so it is the hardest of the four on both axes. Mean sequence length is nearly constant across
categories, so they differ in catalog and user scale rather than in how much
history each user provides; the $20$-row canvas is therefore equally
unconstrained on all four.

\paragraph{Item representation.}

Title, features, category, and description are concatenated and embedded by a
frozen BGE-Multilingual-Gemma2, giving $3{,}584$ dimensions. We PCA-whiten to
$d=128$: project onto the leading $128$ principal components and rescale each
to unit variance. For a centered embedding matrix $E_c=U\Sigma V^\top$,
\begin{equation}
 \zlat_i=V_{:d}^{\top}(\eemb_i-\bar{\eemb})\oslash\bm\sigma,
 \qquad \bm\sigma=\operatorname{diag}(\Sigma_{:d})/\sqrt{N}.
 \label{eq:whitenappendix}
\end{equation}
The basis is stored as \texttt{mean}, \texttt{components} and \texttt{scale},
and is reused unchanged for semantic-ID construction and for the online canvas.

\paragraph{Semantic-ID construction.}
Four stages, applied in order: balanced residual $k$-means; last-level Sinkhorn
deduplication; the SID autoencoder; and margin-ordered catalog deconfliction
(\cref{alg:deconflict}). All datasets use $\nlev=3$ and $\csize=256$.

\begin{itemize}
\item {\bf Balanced residual quantization.} At level $l$, let $D^l_{ik}=\|\res_i^l-\cw_k^l\|_2^2$. After distance
rescaling, Sinkhorn iterations normalize
\begin{equation}
 Q\leftarrow\exp(-\widetilde D^l/\epsilon_s),\qquad
 Q\mathbf 1=\tfrac1N\mathbf 1,\quad
 Q^\top\mathbf 1=\tfrac1K\mathbf 1,
 \label{eq:sinkhornappendix}
\end{equation}
and emit $s_i^l=\arg\max_kQ_{ik}$. The same assignment rule is used both while
fitting the codebook and when encoding the catalog. Residuals update as
$\res_i^{l+1}=\res_i^l-\cw_{s_i^l}^l$.

Settings: $k$-means++ initialization, $25$ Lloyd iterations, $\epsilon_s=0.05$
for $100$ normalization steps, fixed seed $42$. Deduplication uses
$\epsilon=0.003$ for $50$ rounds on the last level only.

\item {\bf SID autoencoder.}
\label{app:sidmethod}
\label{sec:sid_ae}
The candidate policy and reconstructor factorize as
\begin{equation}
 \enc(\sid\mid\zlat)=\prod_{l=1}^{L}\enc(s^l\mid\zlat,s^{<l}),
 \qquad \zhat=\dec(\sid).
 \label{eq:ar_policy}
\end{equation}
Phase A imitates the balanced codes while learning reconstruction:
\begin{equation}
 \mathcal L_A=\sum_{l=1}^{L}\mathrm{CE}
 (\enc(\cdot\mid\zlat,s^{<l}),s_{\mathrm{km}}^l)
 +1-\cossim(\zlat,\zhat)-\lambda_HH(\bar p^{,1}),
 \label{eq:phaseaappendix}
\end{equation}
where $\bar p^{,1}$ is the batch-marginal distribution of the first code. In
Phase B, sampled SIDs receive the reward  
$R(\sid,\zlat)=\cossim(\zlat,\dec(\sid))-\lambda_{\mathrm{col}}
\indic{\sid\text{ is already claimed}}$. With baseline $b$
and frozen Phase-A policy $\encref$,
\begin{equation}
 \mathcal L_{\mathrm{enc}}=-\mathbb E\!\left[(R-b)
 \sum_l\log\enc(s^l\mid\zlat,s^{<l})\right]
 +\sum_l\beta_l\KL(\enc^l\|\encref^l).
 \label{eq:phasebappendix}
\end{equation}
The first level carries no explicit KL anchor; reconstruction supplies an
implicit coarse constraint. An exploration branch occasionally proposes an
otherwise negligible first-level code.

Encoder and decoder are each four Transformer layers, width $192$, four heads,
mean pooling. Phase A runs $300$ epochs at learning rate $10^{-3}$ with equal
cross-entropy and reconstruction weights and $\lambda_H=0.5$. Phase B runs
$400$ epochs, draws four samples per item, clips advantages at $5$, and uses
encoder learning rate $5\times10^{-5}$ (cosine-annealed to $10^{-6}$) and
decoder learning rate $3\times10^{-4}$, with $\lambda_{\mathrm{col}}=1$,
exploration probability $0.2$ and KL weights $(0,0.2,0.2)$. Deconfliction uses
candidate width $W=8$.
\end{itemize}

\begin{algorithm}[t]
\caption{Margin-ordered catalog deconfliction}
\label{alg:deconflict}
\begin{algorithmic}[1]
\Require Candidates $\sid_i^{(1:W)}$ and log-probabilities for every item $i$
\State $m_i\gets\log p_i^{(1)}-\log p_i^{(2)}$; $\mathcal C\gets\emptyset$
\For{$i$ in decreasing order of $m_i$}
  \State $w^*\gets\min\{w:\sid_i^{(w)}\notin\mathcal C\}$
  \If{$w^*$ exists} \State $\sid_i\gets\sid_i^{(w^*)}$
  \Else \State $\sid_i\gets\sid_i^{(1)}$ \Comment{residual collision possible}
  \EndIf
  \State $\mathcal C\gets\mathcal C\cup\{\sid_i\}$
\EndFor
\end{algorithmic}
\end{algorithm}

\begin{figure}[t]
\centering
\includegraphics[width=\linewidth]{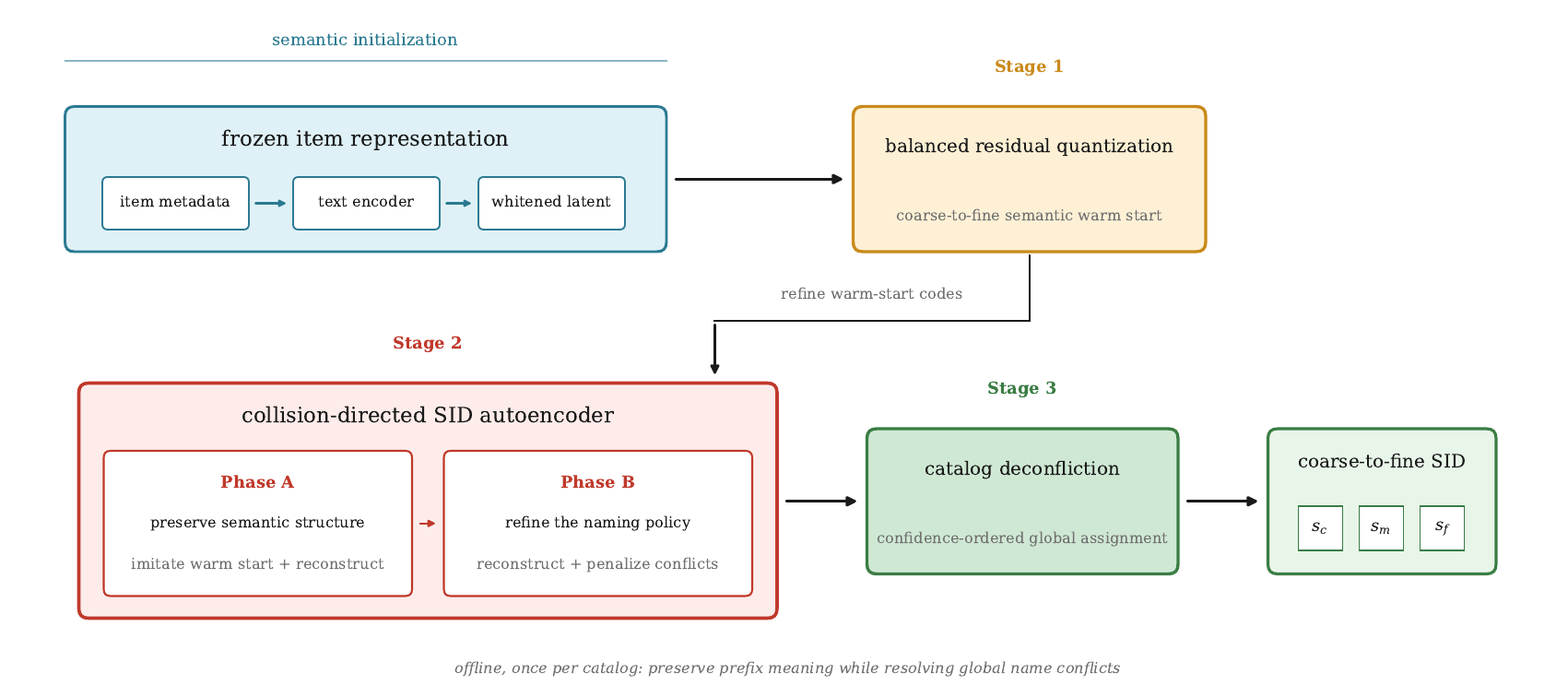}
\caption{Offline semantic-ID construction. The learned stage proposes a ranked
list of candidate IDs for each item on its own. The final stage looks at the
whole catalog at once and gives each item the best candidate that no other item
has taken. If every candidate for an item is already taken, that item keeps its
first choice and a collision remains.}
\label{fig:sidpipelineappendix}
\end{figure}

\paragraph{Extending an existing catalog.}
Growing the catalog reuses the same four stages with two changes. First, no
stage is refitted: the PCA basis, whitening statistics, balanced centroids and
semantic-ID autoencoder are all kept as fitted on the items present at the
time, and a new item's raw embedding is projected through the stored basis
before it is encoded. Second, deconfliction runs over new items only, with
every existing identifier pre-loaded into the claimed set, so an existing item
can never be reassigned and identifiers are stable by construction rather than
by observation. Extension needs a wider candidate list than initial naming,
because the new items compete for what the existing table has left: at $W=8$
some items find no free candidate, and full coverage requires $W\ge64$. We
report $W=256$. \Cref{app:growth} gives the coverage curve and the resulting
recommendation quality.

\paragraph{Recommender and training}
The canvas holds $\Nrows=20$ history rows. The backbone has width $256$, four heads, feed-forward expansion $4\times$ and dropout $0.1$; validation selects two layers for Scientific, Instrument and Arts, and four for Game. The SID head has four layers at width $256$. The masking rate is drawn from $(\varepsilon,1-\varepsilon)$ with $\varepsilon=0.001$. Completion is a single pass: the model fills every masked position at once. No Gaussian noise is added to the canvas at any point, so there is no iterative denoising schedule to specify. The head reads a sequence of $1+\nlev$ tokens: a linear projection of $H_n$, then a start token, then the first $\nlev-1$ codes of the target SID. Attention is causal, so the token that predicts level $l$ sees the state, the start token and the codes of the levels below $l$, and nothing else. 

All levels share one code-embedding table. Index $0$ holds the start token and
code $c$ is stored at index $c+1$, so the same code value at two different
levels maps to the same vector, and the head adds no positional embedding.
Level identity therefore enters in two places. On the output side it is
explicit: the $\csize$ logits for level $l$ come from that level's own output
layer, selected by position in the sequence. On the input side it is not, and
the head must recover it from how many tokens are visible: attention weights
are normalized over the visible window, so the state token, which every
position can see, takes a smaller share as the window grows. Depth is thus
expressed as a mixing proportion rather than as a vector added to the input,
and one embedding row is read differently at each level.

Optimization is AdamW at learning rate $6\times10^{-4}$, weight decay $0.05$, global batch $1024$, for $300$ epochs: the rate rises over $10$ warm-up epochs, then decays on a cosine to $10^{-5}$ over the next $210$ epochs, and stays at $10^{-5}$ for the final $80$. The loss has two terms: semantic-ID cross-entropy (weight $1.0$) and InfoNCE (weight $1.0$) over $250$ popularity-sampled catalog negatives at $\tau=0.07$. The completed latent itself carries no loss. It is supervised only indirectly, through the head that reads it and the contrastive term, so a direct reconstruction objective on the completed slot is not part of the recommender, unlike the semantic-ID autoencoder of \cref{eq:phaseaappendix}, which does reconstruct. Checkpoints are selected by best validation loss and computed every $20$ epochs. Decoding uses a trie-constrained beam of width $50$. Seeds are $2024$--$2027$ in every cell, and the tokenizer is held fixed across model seeds. The reproduced baseline uses the same four seeds on Scientific, Instrument, Game, and Arts. 

\paragraph{Baseline reproduction.} 
We use the short names Scientific, Instrument, Game and Arts for the benchmark
categories Industrial \& Scientific, Musical Instruments, Video Games, and
Arts, Crafts \& Sewing. User and item counts in our dataset match those reported by our
primary baseline exactly, so \cref{tab:main} compares methods on identical
splits.

LLaDA-Rec uses the authors' released category-specific settings: learning rate
$3\times10^{-3}$, weight decay $0.05$ on Scientific and Instrument and $0.001$
on Game, $150$ epochs, per-device batch $1024$, and beam width $50$. Our runs
use one GPU rather than the authors' two-GPU setup. SASRec uses hidden
width $64$, dropout $0.5$, full-catalog cross-entropy, and four seeds.
BERT4Rec uses width $64$, mask probability $0.4$, dropout $0.5$, full-softmax
Cloze training, up to $600$ epochs, and early-stopping patience $8$.

We retrain RPG~\citep{hou2025rpg} rather than quoting it, and our setting
differs from the authors' in three respects. Their configuration encodes items
with a proprietary embedding API at PCA $512$ and caps histories at $50$; we
substitute BGE-Multilingual-Gemma2 at PCA $128$ and cap at $20$, so that every
semantic-ID row in \cref{tab:main} sees the same item text and the same history
length as every other baseline. Because the encoder changed, their codebook and
optimiser defaults no longer transfer, so we reselected $n_{\text{codebook}}$
per dataset on validation NDCG@$10$ and retuned the learning rate and
temperature ($64$, $3\times10^{-3}$, $0.03$, against released values of $32$,
$3\times10^{-4}$, $0.07$); on Instrument the gap between $32$ and $64$ fell
inside seed noise and we took $64$ for consistency with the other categories.
Third, we score the full catalogue at inference instead of using RPG's
semantic-ID decoding graph. That is RPG's accuracy ceiling rather than its
intended operating point, so the accuracy comparison favours RPG and we make no
efficiency claim on its behalf. These deviations do not handicap it: on the
three categories for which a previously published RPG number exists in \cite{shi2025lladarec}, our runs exceed it at Recall@$10$ by $3.1\%$, $4.1\%$ and $8.4\%$.

\section{Complete Recommendation Results}
\label{app:fullresults}

\begin{table}[t]
  \centering
  \small
  \caption{Review-2023 benchmark statistics~\citep{hou2024reviewbenchmark}.  All four categories use the same $\dlat = 128$ whitened representation and the same
  $\nlev\!=\!3$, $\csize\!=\!256$ SID pipeline of \Cref{sec:sid}.}
  \label{tab:datasets}
  \begin{tabular}{llrrc}
    \toprule
    \textbf{Category (ours)} & \textbf{Baseline name} & \textbf{Users} &
    \textbf{Items} & \textbf{Backbone depth} \\
    \midrule
    Industrial \& Scientific & Scientific & $50{,}985$ & $25{,}848$ & $2$ \\
    Musical Instruments      & Instrument & $57{,}439$ & $24{,}587$ & $2$ \\
    Video Games              & Game       & $94{,}762$ & $25{,}612$ & $4$ \\
    
    Arts, Crafts \& Sewing   &Arts       & $197{,}286$ & $89{,}958$ & $2$ \\
    \bottomrule
  \end{tabular}
\end{table}

\begin{table*}[t]
\centering
\caption{Recommendation performance. Results are reported as mean $\pm$ standard deviation. LC-Rec results are taken from \cite{shi2025lladarec}) and therefore have no
local uncertainty estimates. The best reproduced result is bold. }
\label{tab:main}

\setlength{\tabcolsep}{4pt}
\renewcommand{\arraystretch}{1.05}
\scriptsize

\textbf{(a) Recall@$k$}

\begin{tabular}{lllllll}
\toprule
\textbf{Dataset} & \textbf{Method}
& $\mathbf{@1}$ & $\mathbf{@5}$ & $\mathbf{@10}$
& $\mathbf{@20}$ & $\mathbf{@50}$ \\
\midrule

\multirow{6}{*}{Scientific}
& LC-Rec
& $0.0091$ & $0.0280$ & $0.0434$ & --- & --- \\
\cmidrule(lr){2-7}
& SASRec (repro)
& $0.0040\pmstd{.0010}$
& $0.0254\pmstd{.0004}$
& $0.0407\pmstd{.0005}$
& $0.0610\pmstd{.0003}$
& $0.0998\pmstd{.0013}$ \\
& BERT4Rec (repro)
& $0.0049\pmstd{.0002}$
& $0.0190\pmstd{.0003}$
& $0.0313\pmstd{.0006}$
& $0.0491\pmstd{.0012}$
& $0.0847\pmstd{.0015}$ \\
& RPG (repro)
& $0.0083\pmstd{.0006}$
& $0.0262\pmstd{.0005}$
& $0.0407\pmstd{.0006}$
& $0.0603\pmstd{.0008}$
& $0.0965\pmstd{.0008}$ \\
& LLaDA-Rec (repro)
& $\mathbf{0.0097}\pmstd{.0004}$
& $0.0302\pmstd{.0010}$
& $0.0466\pmstd{.0010}$
& $0.0696\pmstd{.0009}$
& $0.1081\pmstd{.0012}$ \\
& \textbf{MaLaCo (ours)}
& $0.0089\pmstd{.0004}$
& $\mathbf{0.0314}\pmstd{.0013}$
& $\mathbf{0.0499}\pmstd{.0011}$
& $\mathbf{0.0750}\pmstd{.0019}$
& $\mathbf{0.1173}\pmstd{.0018}$ \\
\midrule

\multirow{6}{*}{Instrument}& LC-Rec
& $0.0119$ & $0.0379$ & $0.0587$ & --- & --- \\
\cmidrule(lr){2-7}
& SASRec (repro)
& $0.0071\pmstd{.0005}$
& $0.0334\pmstd{.0004}$
& $0.0539\pmstd{.0015}$
& $0.0811\pmstd{.0008}$
& $0.1322\pmstd{.0014}$ \\
& BERT4Rec (repro)
& $0.0076\pmstd{.0003}$
& $0.0291\pmstd{.0008}$
& $0.0473\pmstd{.0001}$
& $0.0722\pmstd{.0003}$
& $0.1200\pmstd{.0010}$ \\
& RPG (repro)
& $0.0118\pmstd{.0003}$
& $0.0371\pmstd{.0004}$
& $0.0567\pmstd{.0006}$
& $0.0826\pmstd{.0007}$
& $0.1310\pmstd{.0007}$ \\
& LLaDA-Rec (repro)
& $\mathbf{0.0122}\pmstd{.0002}$
& $\mathbf{0.0397}\pmstd{.0007}$
& $0.0615\pmstd{.0009}$
& $0.0909\pmstd{.0010}$
& $0.1420\pmstd{.0010}$ \\
& \textbf{MaLaCo (ours)}
& $0.0111\pmstd{.0002}$
& $0.0391\pmstd{.0005}$
& $\mathbf{0.0621}\pmstd{.0008}$
& $\mathbf{0.0932}\pmstd{.0008}$
& $\mathbf{0.1467}\pmstd{.0012}$ \\
\midrule

\multirow{6}{*}{Game}
& LC-Rec
& $0.0165$ & $0.0567$ & $0.0891$ & --- & --- \\
\cmidrule(lr){2-7}
& SASRec (repro)
& $0.0099\pmstd{.0013}$
& $0.0545\pmstd{.0003}$
& $0.0883\pmstd{.0001}$
& $0.1334\pmstd{.0005}$
& $0.2124\pmstd{.0010}$ \\
& BERT4Rec (repro)
& $0.0085\pmstd{.0006}$
& $0.0363\pmstd{.0008}$
& $0.0617\pmstd{.0010}$
& $0.0986\pmstd{.0012}$
& $0.1668\pmstd{.0009}$ \\
& RPG (repro)
& $\mathbf{0.0209}\pmstd{.0003}$
& $0.0609\pmstd{.0005}$
& $0.0925\pmstd{.0002}$
& $0.1358\pmstd{.0001}$
& $0.2097\pmstd{.0005}$ \\
& LLaDA-Rec (repro)
& $0.0198\pmstd{.0003}$
& $\mathbf{0.0613}\pmstd{.0003}$
& $0.0939\pmstd{.0001}$
& $0.1379\pmstd{.0012}$
& $0.2122\pmstd{.0010}$ \\
& \textbf{MaLaCo (ours)}
& $0.0163\pmstd{.0004}$
& $0.0600\pmstd{.0005}$
& $\mathbf{0.0951}\pmstd{.0004}$
& $\mathbf{0.1433}\pmstd{.0007}$
& $\mathbf{0.2244}\pmstd{.0008}$ \\

\midrule

\multirow{5}{*}{Arts}
& SASRec (repro)
& $0.0051\pmstd{.0002}$
& $0.0234\pmstd{.0004}$
& $0.0374\pmstd{.0003}$
& $0.0566\pmstd{.0004}$
& $0.0927\pmstd{.0004}$ \\
& BERT4Rec (repro)
& $0.0043\pmstd{.0003}$
& $0.0177\pmstd{.0002}$
& $0.0291\pmstd{.0003}$
& $0.0460\pmstd{.0004}$
& $0.0783\pmstd{.0004}$ \\
& RPG (repro)
& $\mathbf{0.0097}\pmstd{.0001}$
& $0.0277\pmstd{.0001}$
& $0.0416\pmstd{.0002}$
& $0.0596\pmstd{.0004}$
& $0.0910\pmstd{.0003}$ \\
& LLaDA-Rec (repro)
& $0.0081\pmstd{.0001}$
& $0.0274\pmstd{.0002}$
& $0.0433\pmstd{.0001}$
& $0.0644\pmstd{.0005}$
& $0.0986\pmstd{.0012}$ \\
& \textbf{MaLaCo (ours)}
& $0.0085\pmstd{.0001}$
& $\mathbf{0.0292}\pmstd{.0002}$
& $\mathbf{0.0460}\pmstd{.0002}$
& $\mathbf{0.0692}\pmstd{.0005}$
& $\mathbf{0.1089}\pmstd{.0010}$ \\
\bottomrule
\end{tabular}

\vspace{1.5ex}

\textbf{(b) NDCG@$k$}

\begin{tabular}{llllll}
\toprule
\textbf{Dataset} & \textbf{Method}
& $\mathbf{@5}$ & $\mathbf{@10}$
& $\mathbf{@20}$ & $\mathbf{@50}$ \\
\midrule

\multirow{6}{*}{Scientific}
& LC-Rec
& $0.0186$ & $0.0235$ & --- & --- \\
\cmidrule(lr){2-6}
& SASRec (repro)
& $0.0148\pmstd{.0005}$
& $0.0198\pmstd{.0005}$
& $0.0249\pmstd{.0005}$
& $0.0325\pmstd{.0007}$ \\
& BERT4Rec (repro)
& $0.0119\pmstd{.0002}$
& $0.0159\pmstd{.0003}$
& $0.0203\pmstd{.0004}$
& $0.0274\pmstd{.0005}$ \\
& {RPG (repro)}
& {$0.0173\pmstd{.0004}$}
& {$0.0220\pmstd{.0005}$}
& {$0.0269\pmstd{.0004}$}
& {$0.0340\pmstd{.0004}$} \\
& LLaDA-Rec (repro)
& $0.0200\pmstd{.0006}$
& $0.0253\pmstd{.0005}$
& $0.0311\pmstd{.0005}$
& $0.0387\pmstd{.0005}$ \\
& \textbf{MaLaCo (ours)}
& $\mathbf{0.0201}\pmstd{.0009}$
& $\mathbf{0.0261}\pmstd{.0008}$
& $\mathbf{0.0324}\pmstd{.0011}$
& $\mathbf{0.0408}\pmstd{.0010}$ \\
\midrule

\multirow{6}{*}{Instrument}
& LC-Rec
& $0.0251$ & $0.0318$ & --- & --- \\
\cmidrule(lr){2-6}
& SASRec (repro)
& $0.0203\pmstd{.0004}$
& $0.0269\pmstd{.0007}$
& $0.0337\pmstd{.0006}$
& $0.0438\pmstd{.0007}$ \\
& BERT4Rec (repro)
& $0.0183\pmstd{.0004}$
& $0.0241\pmstd{.0002}$
& $0.0304\pmstd{.0003}$
& $0.0398\pmstd{.0004}$ \\
& RPG (repro)
& $0.0245\pmstd{.0003}$
& $0.0308\pmstd{.0004}$
& $0.0373\pmstd{.0003}$
& $0.0469\pmstd{.0003}$ \\
& LLaDA-Rec (repro)
& $\mathbf{0.0260}\pmstd{.0004}$
& $\mathbf{0.0330}\pmstd{.0004}$
& $\mathbf{0.0404}\pmstd{.0005}$
& $0.0506\pmstd{.0004}$ \\
& \textbf{MaLaCo (ours)}
& $0.0251\pmstd{.0002}$
& $0.0325\pmstd{.0003}$
& $0.0403\pmstd{.0003}$
& $\mathbf{0.0509}\pmstd{.0003}$ \\
\midrule

\multirow{6}{*}{Game}
& LC-Rec
& $0.0366$ & $0.0471$ & --- & --- \\
\cmidrule(lr){2-6}
& SASRec (repro)
& $0.0323\pmstd{.0007}$
& $0.0432\pmstd{.0007}$
& $0.0546\pmstd{.0006}$
& $0.0702\pmstd{.0007}$ \\
& BERT4Rec (repro)
& $0.0223\pmstd{.0007}$
& $0.0304\pmstd{.0008}$
& $0.0397\pmstd{.0008}$
& $0.0532\pmstd{.0007}$ \\
& RPG (repro)
& $\mathbf{0.0412}\pmstd{.0004}$
& $\mathbf{0.0513}\pmstd{.0003}$
& $\mathbf{0.0622}\pmstd{.0003}$
& $0.0769\pmstd{.0003}$ \\
& LLaDA-Rec (repro)
& $0.0407\pmstd{.0003}$
& $0.0512\pmstd{.0002}$
& $\mathbf{0.0622}\pmstd{.0002}$
& $0.0770\pmstd{.0003}$ \\
& \textbf{MaLaCo (ours)}
& $0.0381\pmstd{.0001}$
& $0.0494\pmstd{.0001}$
& $0.0615\pmstd{.0002}$
& $\mathbf{0.0776}\pmstd{.0002}$ \\
\midrule

\multirow{5}{*}{Arts}
& SASRec (repro)
& $0.0143\pmstd{.0002}$
& $0.0189\pmstd{.0002}$
& $0.0237\pmstd{.0003}$
& $0.0308\pmstd{.0003}$ \\
& BERT4Rec (repro)
& $0.0110\pmstd{.0003}$
& $0.0147\pmstd{.0003}$
& $0.0189\pmstd{.0003}$
& $0.0253\pmstd{.0003}$ \\
& RPG (repro)
& $0.0188\pmstd{.0000}$
& $0.0234\pmstd{.0001}$
& $0.0278\pmstd{.0001}$
& $0.0340\pmstd{.0001}$ \\
& LLaDA-Rec (repro)
& $0.0178\pmstd{.0002}$
& $0.0229\pmstd{.0004}$
& $0.0282\pmstd{.0002}$
& $0.0350\pmstd{.0003}$ \\
& \textbf{MaLaCo (ours)}
& $\mathbf{0.0189}\pmstd{.0001}$
& $\mathbf{0.0243}\pmstd{.0001}$
& $\mathbf{0.0301}\pmstd{.0002}$
& $\mathbf{0.0380}\pmstd{.0003}$ \\
\bottomrule
\end{tabular}
\end{table*}

\label{tab:fullmain}

\Cref{tab:main} reports every available cutoff for the locally reproduced SASRec, BERT4Rec, RPG, LLaDA-Rec, and MaLaCo models.  LC-Rec values are quoted from prior work. LC-Rec values
are quoted from \cite{shi2025lladarec}, and therefore have no local uncertainty estimates. For all locally reproduced methods, we report means and standard deviations over four seeds. Because the evaluation contains many metrics and cutoffs but only four runs per method, we treat these results descriptively and do not report inferential significance tests.

\section{Efficiency Details}
\label{app:efficiency}

\begin{table}[t]
  \centering
  \small
  \caption{Inference cost per query. Counts are exact from the two
  configurations. Latency is measured on one A100-40GB in fp32, without TF32 or
  key--value caching, with beam $50$ on both sides, CUDA-synchronized, at batch
  $20$ (amortized throughput, their released \texttt{test\_batch\_size}) and at
  batch $1$ (single-request latency); peak memory is reported at batch $20$
  only and comes from a separate memory-instrumented pass. MaLaCo is timed on
  synthetic inputs, LLaDA-Rec over the full test split inside its own evaluation
  loop. LLaDA-Rec batches its beams, but still
  processes every beam sequence at every denoising step; MaLaCo processes one
  history sequence and confines beam expansion to the short SID head.
  \Cref{app:latency} gives the surrounding sweep and a matched-decoder control
  that separates the decoding pattern from implementation differences.}
  \label{tab:efficiency}
  \begin{tabular}{lcc}
    \toprule
    & \textbf{LLaDA-Rec} & \textbf{MaLaCo (ours)} \\
    \midrule
    Generation mechanism        & iterative masked denoising & single-pass completion \\
    Sequence representation     & $80$ discrete SID tokens & $20$ latent rows \\
    Denoising steps $T$         & $4$ & $\bm{1}$ \\
    Beam width $B$              & $50$ & $50$ \\
    \midrule
    \multicolumn{3}{l}{\emph{Deep backbone} (both $d_{\mathrm{model}}\!=\!256$; theirs $4$ layers, ours $2$)} \\
    \;\; batched forward calls & $T=4$ & $\bm{1}$ \\
    \;\; sequences processed / query & $T\!\times\!B = \bm{200}$ & $\bm{1}$ \\
    \;\; positions per sequence & $84$ & $20$ \\
    \;\; position-evaluations   & $16{,}800$ & $20$ \\
    \midrule
    \multicolumn{3}{l}{\emph{Where the beam search runs}} \\
    \;\; module searched        & the full backbone & the SID head only \\
    \;\; head position-evals    & --- & $352$ \\
    \midrule
    \multicolumn{3}{l}{\emph{Measured cost} (A100-40GB, beam $50$)} \\
    \;\; ms / query, batch $20$ & $13.097$ & $\bm{0.526}$ \\
    \;\; speed-up               & --- & $\bm{24.9\times}$ \\
    \;\; ms / query, batch $1$  & $24.453$ & $\bm{9.984}$ \\
    \;\; speed-up               & --- & $\bm{2.4\times}$ \\
    \;\; peak MiB, batch $20$   & $3{,}013$ & $\bm{92}$ \\
    \midrule
    Total parameters            & $4.75$M & $6.19$M ($2.71 + 3.49$) \\
    \bottomrule
  \end{tabular}

  \vspace{0.4em}
  {\footnotesize Note we are the \emph{larger} model
  ($6.19$M vs.\ $4.75$M): the advantage is
  invocation structure, not parameter count.}
\end{table}

The LLaDA-Rec timing covers the full test split after discarding the first
batch; at batch $20$ the median batch time is $261.931$ ms and the median
per-query cost is $13.097$ ms, indicating little tail skew. MaLaCo's batch-$20$
time is $10.53\pm0.02$ ms, or $0.526$ ms per query. Position-evaluation counts
explain the source of the saving; they are not latency estimates, and the
measured batch-$20$ ratio is $24.9\times$, falling to $2.4\times$ at batch $1$.
\Cref{app:latency} sweeps batch size, beam width and history length, reports
peak memory for both systems, and adds a matched-decoder control.

\section{Semantic-ID Analyses}
\label{app:sidanalysis}

\subsection{Metric definitions: excess collision, purity, and mutual information}
\label{app:sidmetrics}

This subsection defines every quantity reported in
\cref{tab:sidcompact,tab:sidcompactcontrol,tab:purityall,tab:sidcascadeall}
precisely; the main text and table captions use them only in compressed form.

\paragraph{Excess collision.} For a catalog of $N$ items with codes
$s_1,\dots,s_N\in\{1,\dots,\csize\}^{\nlev}$, excess collision is
$(N-|\{s_i\}|)/N$: the fraction of items that would have to be merged with
some other item to make every code unique. It is $0$ exactly when the
assignment is injective.

\paragraph{Purity, and why it cannot be compared across datasets.} Fix an item
attribute $A$ external to the tokenizer (e.g.\ department), with realizations
$a\in\mathcal A$, and partition the catalog into buckets by code value ($c_0$
alone, or the pair $(c_0,c_1)$). Writing $n_k$ for a bucket's size and
$n_{k,a}$ for the number of its items with label $a$,
\[
 \mathrm{purity} = \sum_k \frac{n_k}{N}\max_{a}\frac{n_{k,a}}{n_k},
\]
the size-weighted fraction of each bucket sharing its single most common
label. Purity is bounded below by the \emph{chance purity}
$\max_a n_a/N$ --- the score one dummy bucket achieves by always guessing the
catalog's most common department --- and this floor is a property of the
label distribution alone, not of the tokenizer. Chance purity ranges from
$0.140$ on Scientific ($55$ departments) to $0.466$ on Instrument ($31$,
more skewed; \cref{tab:purityall}), so the raw purities $0.841$ and $0.842$
the two datasets separately achieve are a $6.0\times$ and a $1.8\times$ lift
over chance respectively. Comparing raw purity across datasets therefore
compares numbers with different floors; we report lift, and, more usefully,
the normalized quantity below.

\paragraph{Entropy and mutual information.} Let $\hat p(a)$ be $A$'s empirical
marginal over the catalog. \emph{Entropy}
$H(A)=-\sum_a\hat p(a)\log_2\hat p(a)$ is the average number of bits needed to
state a uniformly drawn item's label given only this marginal --- a property
of the labels alone, independent of any tokenizer, equal to $\log_2|\mathcal
A|$ when every label is equally likely and smaller when the distribution is
skewed. \emph{Mutual information}
\[
 \mathrm{MI}(c_0;A) = H(A) - H(A\mid c_0)
 = \sum_{k,a}\hat p(c_0{=}k,a)\,
 \log_2\frac{\hat p(c_0{=}k,a)}{\hat p(c_0{=}k)\,\hat p(a)}
\]
is the number of bits of that uncertainty removed, on average, once the
level-$0$ code is known. It is symmetric in its two arguments, non-negative,
and exactly $0$ when the code and the label are statistically independent ---
intuitively, it is what a purity-style score would look like if it accounted
for how surprising each match actually is, rather than just counting matches.

\paragraph{The uncertainty coefficient $U$.} Raw mutual information inherits
the same cardinality sensitivity as purity: a codebook with more
distinguishable buckets can trivially carry more bits about a fine-grained
attribute, and $\mathrm{MI}$ has no fixed upper bound to compare it against.
We therefore report
\[
 U(A\mid c_0) = \frac{\mathrm{MI}(c_0;A)}{H(A)} \in [0,1],
\]
Theil's uncertainty coefficient: the \emph{fraction} of the attribute's own
entropy that the code resolves. Normalizing by $H(A)$ itself makes $U$
comparable across attributes and datasets with different numbers of
categories, which raw purity is not. On Scientific,
$U(\text{department}\mid c_0)=0.818$ against Instrument's $0.736$: despite
Instrument's higher raw purity ($0.842$ versus $0.841$) and much higher
chance floor ($0.466$ versus $0.140$), the level-$0$ code resolves
\emph{more} of Scientific's department uncertainty in relative terms. This is
the reading the main text quotes; raw purity alone would suggest the opposite
ordering.

\paragraph{Baseline input space.} \Cref{tab:sidcompact}'s \emph{RQ-VAE $+$
Sinkhorn, last level} row is the published recipe run on the raw item
embedding, not on our PCA-$128$ input --- so its collision and purity numbers
reflect a different input space as well as a different quantizer.
\Cref{tab:quantizer_matched} isolates the quantizer alone by matching the
input space to PCA-$128$ for both methods.

\paragraph{Why deduplicate only the last level?} \Cref{tab:sidcompactcontrol}
isolates this design choice on Scientific. Running Sinkhorn deduplication on
\emph{every} level removes more collision than the shipped recipe
($0.2515\%$ versus $0.6809\%$ excess), but it does so by reassigning coarse
codes to satisfy a balance constraint unrelated to semantic content:
level-$0$ department purity falls from $0.842$ to $0.621$ and $U$ from
$0.819$ to $0.482$, roughly halving how much department information the
coarse code carries. Deduplicating only the last level leaves the coarse
hierarchy untouched \emph{exactly} rather than approximately: $c_0$ and $c_1$
are byte-identical before and after for all $25{,}848$ items, so every
column except collision is unchanged. The SID autoencoder then closes the
remaining gap to injectivity, editing the level-$0$ code of $0.10\%$ of items.

%
\begin{table}[h]
  \centering
  \small
  \setlength{\tabcolsep}{4.5pt}
  \caption{Why deduplicate only the last level? Scientific, same cascade and
  metrics as \cref{tab:sidcompact} (definitions in \cref{app:sidmetrics}).
  Running Sinkhorn deduplication on every level removes more collision than
  restricting it to the last level, but only by reassigning coarse codes to
  satisfy a balance constraint unrelated to semantic content, which roughly
  halves department purity and $U$.}
  \label{tab:sidcompactcontrol}
  \begin{tabular}{lrrrr}
    \toprule
    Output vocabulary & Excess coll. & $c_0$ dept.\ pur. & $(c_0c_1)$ leaf pur. & $U(\text{dept}\mid c_0)$ \\
    \midrule
    Balanced residual $k$-means                     & $25.5455\%$ & $0.842$ & $0.835$ & $0.819$ \\
    \quad $+$ Sinkhorn dedup, \emph{last level} (shipped) & $\mathbf{0.6809\%}$ & $\mathbf{0.842}$ & $\mathbf{0.835}$ & $\mathbf{0.819}$ \\
    \quad $+$ Sinkhorn dedup, \emph{all levels} (control) & $0.2515\%$ & $0.621$ & $0.733$ & $0.482$ \\
    \bottomrule
  \end{tabular}
\end{table}

\subsection{Collision cascade across datasets}
\begin{table}[t]
  \centering
  \small
  \setlength{\tabcolsep}{5pt}
  \caption{Collision cascade and refinement edits, all four datasets, full
  catalog ($\nlev=3$, $\csize=256$). \emph{Upper block}: excess collision
  $(N-|\text{unique}|)/N$ after each cumulative stage. \emph{Lower block}: the
  fraction of items whose level-$l$ code the last stage changed --- monotone in
  depth everywhere, so the stage that buys injectivity edits the coarse codes
  hardly at all. The Arts column is the champion tokenizer, fitted on all
  $89{,}958$ items at once; \cref{tab:collision_cascade} reports the
  incremental construction, which fits on the $67{,}468$ existing items and
  reaches two excess identifiers rather than eleven.}
  \label{tab:sidcascadeall}
  \begin{tabular}{lrrrr}
    \toprule
    & \textbf{Scientific} & \textbf{Instrument} & \textbf{Game} & \textbf{Arts} \\
    \midrule
    Catalog size $N$ & $25{,}848$ & $24{,}587$ & $25{,}612$ & $89{,}958$ \\
    \midrule
    \multicolumn{5}{l}{\emph{Excess collision, cumulative stages}} \\
    Balanced residual $k$-means        & $25.55\%$ & $18.12\%$ & $18.34\%$ & $31.04\%$ \\
    \quad $+$ Sinkhorn dedup           & $0.681\%$ & $0.557\%$ & $0.980\%$ & $1.557\%$ \\
    \quad $+$ SID-AE $+$ assignment    & $\mathbf{0.0039\%}$ & $\mathbf{0.0000\%}$ & $\mathbf{0.0078\%}$ & $\mathbf{0.0122\%}$ \\
    \quad\quad excess items            & $1$ & $0$ & $2$ & $11$ \\
    \quad\quad items sharing a tuple   & $2$ & $0$ & $4$ & $19$ \\
    \midrule
    \multicolumn{5}{l}{\emph{Items whose code the last stage changed}} \\
    Level $0$ & $0.10\%$ & $0.17\%$ & $0.28\%$ & $0.21\%$ \\
    Level $1$ & $0.21\%$ & $0.27\%$ & $0.31\%$ & $0.54\%$ \\
    Level $2$ & $0.94\%$ & $0.81\%$ & $1.29\%$ & $2.33\%$ \\
    Any level & $1.06\%$ & $0.99\%$ & $1.55\%$ & $2.63\%$ \\
    \bottomrule
  \end{tabular}
\end{table}

\Cref{tab:sidcascadeall} reports the complete construction cascade on all four
catalogs. Last-level Sinkhorn deduplication removes most conflicts, and the
SID autoencoder plus catalog assignment closes the remaining two orders of
magnitude. The final refinement edits the level-$0$ code for at most $0.28\%$
of items and concentrates its changes at the last level, supporting the claim
that coarse semantic organization is preserved while collisions are removed.

\subsection{Input-matched quantizer comparison}
\label{app:deconfound}
\begin{table}[t]
  \centering
  \small
  \setlength{\tabcolsep}{5pt}
  \caption{Input-matched quantizer comparison on Scientific
  ($\csize\!=\!256$, $\nlev\!=\!3$). All arms use the same SID-AE and beam
  refinement. The middle column trains the RQ-VAE from the same PCA-$128$
  information source used by balanced $k$-means. ``Matched'' does not equalize
  the internal dimension: RQ-VAE compresses to $64$ dimensions before
  quantization, whereas balanced $k$-means operates directly in $128$
  dimensions. Sinkhorn deduplication is omitted in all three arms to isolate
  the quantizer.}
  \label{tab:quantizer_matched}
  \begin{tabular}{lrrr}
    \toprule
    & \multicolumn{2}{c}{\textbf{RQ-VAE $+$ SID-AE $+$ beam}} & \textbf{Ours} \\
    \cmidrule(lr){2-3}
    \textbf{Metric}
      & \textit{on $3584$-d} & \textit{on PCA-$128$ (matched)}
      & \textit{bal.\ $k$-means on PCA-$128$} \\
    \midrule
    Excess collision \%          & $0.031$ & $\bm{0.000}$ & $0.031$ \\
    $c_0$ codes used             & $256$   & $256$   & $256$ \\
    \midrule
    \multicolumn{4}{l}{\emph{Department purity, per level}} \\
    \;\; $c_0$                   & $0.787$ & $0.789$ & $\bm{0.836}$ \\
    \;\; $c_1$                   & $0.206$ & $\bm{0.395}$ & $0.376$ \\
    \;\; $c_2$                   & $0.175$ & $0.185$ & $\bm{0.254}$ \\
    \midrule
    \multicolumn{4}{l}{\emph{Leaf-category purity by prefix}} \\
    \;\; $(c_0)$                 & $0.413$ & $0.489$ & $\bm{0.544}$ \\
    \;\; $(c_0,c_1)$             & $\bm{0.897}$ & $0.855$ & $0.830$ \\
    \;\; $(c_0,c_1,c_2)$         & $1.000$ & $1.000$ & $1.000$ \\
    \midrule
    \multicolumn{4}{l}{\emph{$U(A\mid c_0)$ --- fraction of $A$ determined by $c_0$}} \\
    \;\; department              & $0.768$ & $0.757$ & $\bm{0.804}$ \\
    \;\; sub-category            & $0.720$ & $0.751$ & $\bm{0.788}$ \\
    \;\; leaf category           & $0.660$ & $0.698$ & $\bm{0.734}$ \\
    \;\; brand/store             & $0.531$ & $0.538$ & $0.559$ \\
    \bottomrule
  \end{tabular}
\end{table}

The matched comparison fixes the PCA-$128$ information source, although the
internal dimensions still differ: the RQ-VAE compresses to $64$ dimensions,
whereas balanced $k$-means acts directly in $128$ dimensions. Balanced
$k$-means has higher level-$0$ department purity ($0.836$ versus $0.789$),
while the matched RQ-VAE has zero excess collision and higher level-$1$
department purity. The two tokenizers are therefore complementary rather than
uniformly ordered.

\subsection{Semantic hierarchy across datasets}
\begin{table}[t]
  \centering
  \small
  \setlength{\tabcolsep}{5pt}
  \caption{Taxonomy probes for the shipped SK-hybrid tokenizer
  ($\nlev=3$, $\csize=256$), all four datasets. Purity is the size-weighted
  fraction of each bucket sharing its dominant label;
  $U(A\mid c_0)=\mathrm{MI}(c_0;A)/H(A)$ is the fraction of attribute $A$
  determined by the level-$0$ code. \emph{Raw purity is not comparable across
  columns}: chance purity, the majority department's share, ranges from
  $0.140$ on Scientific to $0.466$ on Instrument, so the same $0.84$ is a
  $6.0\times$ lift on one and $1.8\times$ on the other. The $U$ block is
  cardinality-fair and is what the main text quotes. Every arm here is
  descriptive --- these labels are never a training target and never a
  retrieval target.}
  \label{tab:purityall}
  \begin{tabular}{lrrrr}
    \toprule
    \textbf{Metric} & \textbf{Scientific} & \textbf{Instrument}
                    & \textbf{Game} & \textbf{Arts} \\
    \midrule
    Catalog size                     & $25{,}848$ & $24{,}587$ & $25{,}612$ & $89{,}958$ \\
    Departments                      & $55$ & $31$ & $47$ & $33$ \\
    Chance $c_0$ purity              & $0.140$ & $0.466$ & $0.457$ & $0.205$ \\
    \midrule
    \multicolumn{5}{l}{\emph{Department purity, per level}} \\
    \;\; $c_0$                       & $0.841$ & $\bm{0.842}$ & $0.668$ & $0.804$ \\
    \;\; \quad lift over chance      & $\bm{6.0\times}$ & $1.8\times$ & $1.5\times$ & $3.9\times$ \\
    \;\; $c_1$                       & $0.393$ & $0.544$ & $\bm{0.589}$ & $0.425$ \\
    \;\; $c_2$                       & $0.208$ & $0.484$ & $\bm{0.485}$ & $0.257$ \\
    \midrule
    \multicolumn{5}{l}{\emph{Leaf-category purity by prefix}} \\
    \;\; $(c_0)$                     & $0.553$ & $0.590$ & $\bm{0.694}$ & $0.601$ \\
    \;\; $(c_0,c_1)$                 & $0.835$ & $0.832$ & $\bm{0.839}$ & $0.801$ \\
    \;\; $(c_0,c_1,c_2)$             & $1.000$ & $1.000$ & $1.000$ & $1.000$ \\
    \midrule
    \multicolumn{5}{l}{\emph{$U(A\mid c_0)$ --- fraction of $A$ determined by $c_0$}} \\
    \;\; department                  & $\bm{0.818}$ & $0.736$ & $0.395$ & $0.713$ \\
    \;\; sub-category                & $\bm{0.800}$ & $0.752$ & $0.457$ & $0.729$ \\
    \;\; leaf category               & $\bm{0.743}$ & $0.723$ & $0.585$ & $0.723$ \\
    \;\; brand/store                 & $0.562$ & $\bm{0.567}$ & $0.512$ & $0.499$ \\
    \bottomrule
  \end{tabular}
\end{table}

Raw purity cannot be compared directly across datasets because the majority
department share ranges from $0.140$ on Scientific to $0.466$ on Instrument.
The normalized $U(A\mid c_0)=I(c_0;A)/H(A)$ rows provide the cardinality-aware
view used in the main text. These labels are descriptive probes only: they are
never training or retrieval targets.

\subsection{Controlled auxiliary-loss ablation}
%
%
%
%
%
\begin{table}[H]
  \centering
  \small
  \setlength{\tabcolsep}{4pt}
  \caption{Loss composition on Scientific with vocabulary and capacity fixed.
  \emph{Top:} given the SID head, the auxiliary continuous loss is ordered
  contrastive $>$ none. \emph{Bottom:} removing the SID
  objective entirely leaves only a contrastive projection to retrieve from, and
  costs roughly two-thirds of ranking quality --- which is why the discrete
  read-out exists.}
  \label{tab:loss_composition}
  \tiny
  \resizebox{\linewidth}{!}{%
  \begin{tabular}{lccccccl}
    \toprule
    \textbf{Objective} & $\mathbf{@1}$ & $\mathbf{@5}$ & $\mathbf{@10}$
    & $\mathbf{@20}$ & $\mathbf{@50}$ & $\mathbf{n}$ & \textbf{read-out} \\
    \midrule
    \textbf{SID $+$ InfoNCE (ours)}
      & $\mathbf{0.0089}\pmstd{.0004}$ & $\mathbf{0.0314}\pmstd{.0013}$
      & $\mathbf{0.0499}\pmstd{.0011}$ & $\mathbf{0.0750}\pmstd{.0019}$
      & $\mathbf{0.1173}\pmstd{.0018}$ & $4$ & SID beam \\
    SID only (balanced $k$-means tokenizer)
      & $0.0079\pmstd{.0003}$ & $0.0280\pmstd{.0007}$ & $0.0455\pmstd{.0006}$
      & $0.0690\pmstd{.0010}$ & $0.1111\pmstd{.0017}$ & $4$ & SID beam \\
    \midrule
    InfoNCE only, no SID head$^{\dagger}$
      & $0.00194\pmstd{.00016}$ & $0.00925\pmstd{.00032}$
      & $0.01589\pmstd{.00023}$ & $0.02657\pmstd{.00038}$
      & $0.04900\pmstd{.00017}$ & $4$ & cosine \\
    \bottomrule \\
  \end{tabular}}
\end{table}

The first two rows differ only in the auxiliary objective---vocabulary,
capacity, SID head, beam read-out and seeds are held fixed---so the gap
isolates InfoNCE rather than any tokenizer or decoder change. It helps at every
depth, but not uniformly: the absolute gain grows with $k$, from $+0.0010$ at
$@1$ to $+0.0062$ at $@50$, while the relative gain falls from about $13\%$ to
$6\%$. The contrastive term therefore sharpens the ordering among candidates
the beam already reaches more than it widens what the beam reaches at all.

The third row removes the SID objective instead of the auxiliary one. With
$\texttt{sid\_loss\_weight}{=}0$ no discrete head is constructed, so the only
available read-out is full-catalog cosine retrieval over the contrastive
projection; it is $\mathrm{R}@k$ rather than SID-beam $\mathrm{H}@k$, and the
two families are not comparable cell for cell. What is comparable is the
profile: retention against the full model \emph{rises} with depth, from $22\%$
at $@1$ to $32\%$ at $@10$ and $42\%$ at $@50$, so the continuous projection
degrades worst precisely at the head of the ranking. Read together the two
comparisons agree from opposite directions---rank-$1$ is where the discrete
structure and the continuous signal each contribute proportionally most, and
neither alone recovers it. This is also the complement of \cref{tab:main},
where the factorized model gains at depth and concedes rank-$1$: the auxiliary
signal is what buys back head precision.

One caveat on precision. The SID$+$InfoNCE row is evaluated on the full test
set while the other two use the $5{,}120$-row subsample, so the orderings and
the shape of both profiles are reliable, but the individual magnitudes should
not be read to the fourth decimal.

\section{Catalog-Growth Details}
\label{app:growth}
\begin{table}[H]
  \centering
  \small
  \caption{Where collisions are removed, Arts. Each row applies one stage of
  the naming pipeline to the $67{,}468$ existing items, except the last, which
  additionally inserts the $22{,}490$ new items by deconfliction. Balanced
  $k$-means alone leaves more than a quarter of the catalog sharing a tuple;
  Sinkhorn deduplication and the SID autoencoder remove almost all of it. The
  final stage --- the one that grows the catalog by a third --- introduces
  \emph{no} new collision, and the two residual duplicates are the same two
  already present among the existing items.}
  \label{tab:collision_cascade}

  \resizebox{\linewidth}{!}{%
  \begin{tabular}{llrrrr}
    \toprule
    & \textbf{Stage} & \textbf{Items} & \textbf{Unique tuples} & \textbf{Duplicates} & \textbf{Collision} \\
    \midrule
    1 & Balanced residual $k$-means            & $67{,}468$ & $48{,}303$ & $19{,}165$ & $28.41\%$ \\
    2 & \quad $+$ Sinkhorn deduplication       & $67{,}468$ & $66{,}588$ & $880$      & $1.30\%$ \\
    3 & \quad $+$ SID autoencoder, beam-$8$    & $67{,}468$ & $67{,}466$ & $2$        & $0.0030\%$ \\
    \midrule
    4 & \quad $+$ deconflicted extension \scriptsize($+22{,}490$ new items)
                                               & $89{,}958$ & $89{,}956$ & $2$        & $\mathbf{0.0022\%}$ \\
    \bottomrule
    \multicolumn{6}{l}{\footnotesize Stage 4 introduces $0$ collisions: no two new items share a tuple, and no new} \\
    \multicolumn{6}{l}{\footnotesize item lands on an occupied existing tuple. The $2$ residual duplicates are} \\
    \multicolumn{6}{l}{\footnotesize inherited from stage $3$; the existing block is byte-identical throughout.} \\
    \multicolumn{6}{l}{\footnotesize Greedy assignment without deconfliction introduces $9{,}032$ collisions here.} \\
  \end{tabular}}
\end{table}

\begin{table}[H]
  \centering
  \small
  \caption{Freezing the semantic vocabulary across catalog growth, Arts.
  The naming pipeline is fitted on the oldest $67{,}468$ items; the newest
  $22{,}490$ are inserted by deconfliction alone. \emph{Top:} the vocabulary
  extends cleanly, and does so deterministically. \emph{Bottom:} naming an item
  is not the same as retrieving it --- a frozen sequence model never emits the
  new codes, and random unoccupied codes score identically, so semantic
  placement buys nothing while the decoder is frozen. Values in panel~(b) are four-seed means $\pm$ standard deviations
evaluated on the complete test set.}
  \label{tab:catalog_growth}

  \begin{tabular}{lccc}
    \multicolumn{4}{l}{\emph{(a) Extending the vocabulary to $22{,}490$ unseen items}} \\
    \toprule
    \textbf{Candidate width} & \textbf{Coverage} & \textbf{Introduced collisions} & \textbf{Level-0 agreement} \\
    \midrule
    $W\!=\!8$     & $0.9844$          & $0$          & $0.7796$ \\
    $W\!=\!16$    & $0.9989$          & $0$          & $0.7810$ \\
    $W\!=\!32$    & $0.9999$          & $0$          & $0.7812$ \\
    $W\!\geq\!64$ & $\mathbf{1.0000}$ & $\mathbf{0}$ & $\mathbf{0.7812}$ \\
    \bottomrule
    \multicolumn{4}{l}{\footnotesize Existing SIDs are byte-identical throughout (identifier churn $=0$).} \\
    \multicolumn{4}{l}{\footnotesize Level-0 agreement: fraction of new items sharing a first code with their} \\
    \multicolumn{4}{l}{\footnotesize nearest existing neighbour in latent space; chance is $0.0083$.} \\
    \multicolumn{4}{l}{\footnotesize Greedy assignment without deconfliction introduces $9{,}032$ collisions at $W\!=\!256$.} \\
  \end{tabular}

  \vspace{0.9em}

  \begin{tabular}{llccc}
    \multicolumn{5}{l}{\emph{(b) Retrieval on the extended catalog (R@$10$, beam $50$)}} \\
    \toprule
    \textbf{Sequence model} & \textbf{Vocabulary} & \textbf{New} & \textbf{Existing} & \textbf{Overall} \\
    & & \scriptsize$n{=}50{,}542$ & \scriptsize$n{=}146{,}744$ & \scriptsize$n{=}197{,}286$ \\
    \midrule
    frozen       & extended, deconflicted
      & $0.0000$ & $0.0579\pmstd{0.0004}$ & $0.04305\pmstd{0.00027}$ \\
    frozen       & extended, random codes
      & $0.0000$ & $0.0579\pmstd{0.0004}$ & $0.04305\pmstd{0.00027}$ \\
    head adapted & extended, deconflicted
      & $0.0105\pmstd{0.0004}$ & $0.0491\pmstd{0.0004}$ & $0.03921\pmstd{0.00035}$ \\
    \midrule
    retrained    & extended, deconflicted
      & $0.0098\pmstd{0.0003}$ & $0.0575\pmstd{0.0007}$ & $0.04526\pmstd{0.00057}$ \\
    retrained    & refitted on full catalog
      & $0.0110\pmstd{0.0003}$ & $0.0580\pmstd{0.0002}$ & $0.04598\pmstd{0.00023}$ \\
    \bottomrule
  \end{tabular}
\end{table}

\paragraph{Item-arrival partition and fitting discipline.}
We partition items by the timestamp of their first recorded interaction.
Timestamps are available for all $89{,}958$ Arts items. The oldest $67{,}468$
items form the existing catalog and the newest $22{,}490$ form the arriving
block. This is a catalog-age partition, not a global chronological split: the
benchmark's per-user leave-one-out assignment is unchanged, so the experiment
isolates whether a vocabulary fitted on an older catalog can name a later block
without identifier churn, and does not simulate end-to-end deployment or
temporal drift in user behaviour. The
PCA-$128$ basis, whitening statistics, balanced centroids, and SID autoencoder
are fitted on existing items only; new-item embeddings are projected into this
frozen space before assignment. The unchanged leave-one-out test set contains
$50{,}542$ new-item targets and $146{,}744$ existing-item targets.


\paragraph{What each arm trains on.}
The three regimes in \cref{tab:catalog_growth}(b) differ in which rows the
recommender sees, so we state each separately.

The \emph{frozen} arms reuse a recommender trained only on histories from which
every arriving item has been removed. Filtering drops $37{,}779$ of the
$197{,}286$ users ($19.15\%$), reducing the corpus from $912{,}046$ to
$713{,}699$ rows across the four splits and the training split itself from
$320{,}188$ to $235{,}178$ windows; a leakage check confirms that no arriving
item occurs in any of them. Filtering applies
to training sequences only: evaluation uses the original, unfiltered test rows,
so test histories retain their arriving items and a user dropped from training
is still evaluated. These arms measure what a deployed model does when an item
has been named but never learned.

The \emph{head-adapted} arm keeps that backbone frozen and updates only the
semantic-ID head, under the semantic-ID cross-entropy alone: neither the
InfoNCE term nor any reconstruction term is applied, and the backbone is
asserted to remain in evaluation mode throughout. Optimization uses learning
rate $10^{-4}$ and batch $512$. Its supervision comes from the \emph{validation}
split: real user histories whose held-out target is an arriving item, so the
hidden states the head is tuned on match those it meets at evaluation. Each
batch is a $75/25$ mixture, three quarters of it existing-item histories drawn
from the same split; without this rehearsal the head trades away existing-item
recall far more steeply. Because the arm consumes the validation split for
training, it selects nothing on validation. Disjointness from the test rows is
asserted three ways --- window key, full item sequence, and per-user target
identity --- and any row colliding with another user's test window is removed
before training. A zero-step control must reproduce the frozen numbers,
otherwise the run is discarded.

Because that arm trains on the validation split, no held-out data remains on
which a step count could be chosen. We therefore fixed the budget in advance
rather than selecting it: the sweep ran $\{0,500,1000,2000,5000\}$ steps for
every seed, and the table reports the endpoint. New-item recall rises
monotonically across the sweep ($0.0000$, $0.0025$, $0.0052$, $0.0076$,
$0.0105$) while existing-item recall falls monotonically ($0.0579$, $0.0564$,
$0.0556$, $0.0540$, $0.0491$), so the endpoint is the most favourable point in
the sweep for this arm on the new-item slice and the least favourable on the
other two. Reporting it therefore states a bound rather than a tuned result:
even at its most new-item-favourable setting, head-only adaptation leaves
pooled Recall@$10$ at $0.03921$, below the frozen baseline of $0.04305$, and
pooled recall exceeds that baseline at no step count in the sweep --- the best
pooled point, $1000$ steps, reaches $0.04271$.

The \emph{retrained} arm differs in kind. The recommender is trained from
scratch on the full, unfiltered corpus of $197{,}286$ users and $912{,}046$
rows, of which $320{,}188$ are training windows and the remaining three splits
hold $197{,}286$ each. Arriving items do occur in those training windows:
$813{,}901$ occurrences across $110{,}474$ of the $320{,}188$. Throughout, a
\emph{window} is one training example, history and target together, and an
\emph{occurrence} counts every arriving-item position inside such examples.
Only the naming pipeline
remains fitted on the $67{,}468$ existing items. Its comparison partner is a
recommender trained on exactly the same rows with a refitted full-catalog
vocabulary, so the two differ only in where the identifiers came from.

No arriving item occurs in the initial recommender-training corpus used by
either the frozen or the head-adapted arm. The frozen arm receives no further
supervision of any kind. The head-adapted arm then updates the SID head on the
former validation rows whose targets are arriving items, so it \emph{does} see
arriving-item supervision during adaptation, though never during backbone
training. The retrained arm trains the whole recommender from scratch on the
unfiltered corpus, where arriving items appear in both histories and targets.
The zero-exposure statement therefore covers the frozen arm and the
head-adapted arm before adaptation, and neither the adaptation phase nor the
retrained arm. Note also
that the split is over the \emph{catalog}, not the timeline: the leave-one-out
train, validation and test assignment is unchanged from the main experiments,
which keeps these rows directly comparable to \cref{tab:main} and separates the
effect of an item being new from any drift in user behaviour.


\paragraph{Collision-free insertion relative to the existing table.}
\Cref{tab:collision_cascade} shows that balanced residual $k$-means leaves
$28.41\%$ excess collision, last-level deduplication reduces it to $1.30\%$,
and the SID autoencoder reduces it to two duplicate tuples among the existing
items. Inserting all $22{,}490$ new items introduces no additional collision
and leaves every existing SID unchanged. The two duplicates in the extended
table are inherited from the existing block, not created by insertion.

\paragraph{Assignment coverage and retrieval.}
\Cref{tab:catalog_growth}(a) reaches complete assignment coverage at
$W\geq64$ with zero introduced collisions. Moreover, $78.1\%$ of new items
share their first code with their nearest existing latent neighbor, compared
with a $0.83\%$ chance rate. These are deterministic properties of the
assignment.

\Cref{tab:catalog_growth}(b) separates naming from recommendation. A frozen
sequence model obtains zero new-item Recall@$10$, and random unoccupied codes
produce the same result. Head-only adaptation recovers new-item recall but
reduces existing-item and pooled recall. The frozen arm differs from the refitted champion by only $-0.26\%$ on
the existing-item slice ($0.05788$ versus $0.05803$), despite never
having trained on the arriving interactions. This pair differs in both
vocabulary and training data, so it isolates neither factor. We report
it only to show that withholding the arriving items leaves performance
on the rest of the catalog nearly unchanged, not as evidence of
statistical equivalence. The vocabulary is isolated by the
retrained pair, where both arms see the same rows. After full retraining, the extended-vocabulary arm obtains
$0.04526 \pm 0.00057$ overall Recall@10, compared with
$0.04598 \pm 0.00023$ for the refitted-vocabulary arm, a 1.6\%
relative difference. Their existing-item means differ by $0.0005$
($0.0575 \pm 0.0007$ versus $0.0580 \pm 0.0002$), while the larger
remaining difference is concentrated in newly inserted items. 
%
%

\section{Latency: Sweep and Matched-Decoder Control}
\label{app:latency}

\Cref{tab:efficiencycompact} reports a single operating point. This appendix
reports the surrounding sweep, states the measurement protocol in full, and
adds a control that separates two claims the headline ratio conflates.

\begin{figure}[t]
\centering
\includegraphics[width=\linewidth]{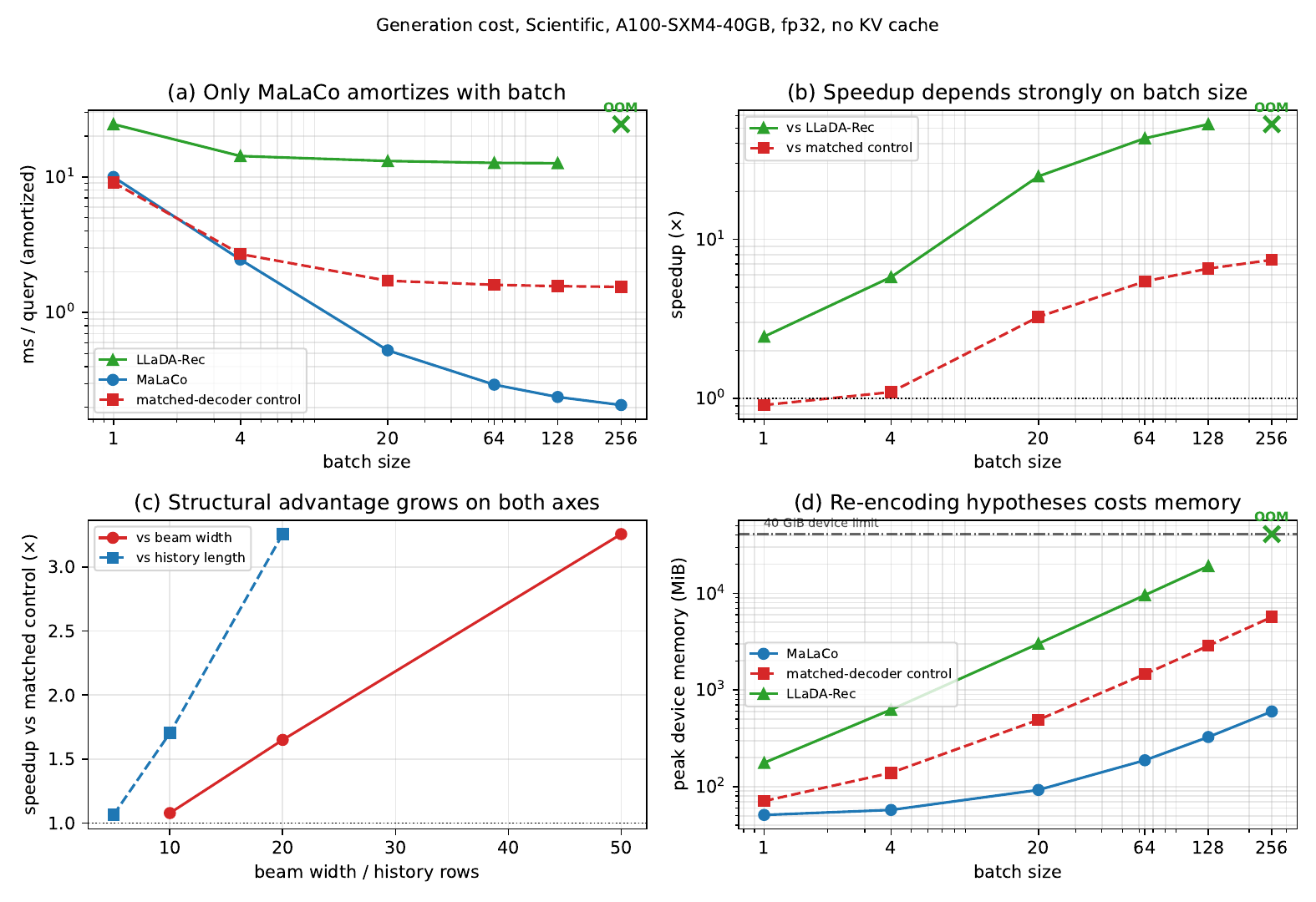}
\caption{Generation cost on Scientific. (a) Amortized cost per query against
batch size; MaLaCo falls by $48\times$ across the range while LLaDA-Rec falls by
$1.9\times$. (b) The resulting speedup, which grows from $2.4\times$ to
$52.9\times$ with batch size alone. (c) Speedup over the matched-decoder control
as beam width and history length grow. (d) Peak device memory; LLaDA-Rec
reaches $19.1$\,GB at batch $128$ and exhausts the $40$\,GB device at $256$,
where MaLaCo uses $599$\,MiB. All MaLaCo and
control points are medians over $3$ runs of $30$ timed calls on one
A100-SXM4-40GB in fp32 without KV caching; LLaDA-Rec points are medians over the
full test split on the same device.}
\label{fig:latencysweep}
\end{figure}

\paragraph{What the headline number is, and is not.}
The headline $0.526$\,ms figure is a batch of $20$ queries divided by $20$. It
is an \emph{amortized} cost under batching, not the latency of a single
request, and the $25\times$ ratio it produces is a property of that batch size
rather than of the method. Both systems were re-timed here on one device across
batch sizes (\cref{tab:latencysweep}), and the ratio moves with it:
$2.4\times$ at batch $1$, $5.8\times$ at $4$, $24.9\times$ at $20$,
$43.1\times$ at $64$ and $52.9\times$ at $128$. The
reason is visible in \cref{fig:latencysweep}a. MaLaCo amortizes steeply, from
$9.984$ to $0.208$\,ms per query between batch $1$ and $256$, a factor of $48$.
LLaDA-Rec barely amortizes at all, from $24.453$ to $12.617$\,ms, a factor of
$1.9$, because its cost is dominated by re-encoding $50$ hypotheses through the
backbone at every denoising step and batching cannot remove that work. A single
ratio therefore cannot summarise this comparison; the operating point has to be
stated with it.

\paragraph{Online latency.}
At batch $1$ --- one request, nothing to amortize --- MaLaCo costs
$9.984$\,ms per query against LLaDA-Rec's $24.453$, a reduction of
$2.4\times$. This is the figure to read as latency. The $24.9\times$ at batch
$20$ is a throughput figure at that system's released
\texttt{test\_batch\_size}. Both are measured; they answer different questions.

\paragraph{A matched-decoder control.}
A ratio between two codebases cannot separate the architecture from the
implementation. We therefore add a control that holds everything fixed except
the decoding pattern: the \emph{same} backbone, the \emph{same} weights, the
\emph{same} harness, device and precision, but invoked the way a masked
diffusion decoder must invoke it --- $T=4$ forward passes, each over
$\text{batch}\times\text{beam}$ rows, because every hypothesis is re-encoded at
every denoising step. Any gap between MaLaCo and this control is attributable
to \emph{where beam search runs} and to nothing else. The control is
deliberately conservative: it re-encodes our $20$-row history rather than
LLaDA-Rec's $84$-position sequence, and it uses our two-layer backbone rather
than their four, so it understates the cost of the pattern it models.

\begin{table}[t]
\caption{Measurement protocol and environment for \cref{tab:latencysweep} and \cref{fig:latencysweep}.}
\label{tab:latencyprotocol}
\centering
\scriptsize
\begin{tabular}{ll}
\toprule
Setting & Value \\
\midrule
GPU & A100-SXM4-40GB \\
Driver & 595.91.07 \\
PyTorch / CUDA / cuDNN & 2.9.1+cu128 / 12.8 / 91002 \\
Python & 3.11.0 \\
Precision & fp32, TF32 matmul disabled, no autocast \\
KV caching & none (all position-evaluations counted) \\
Warmup & 5 calls, discarded \\
Timed calls & 30 per run, 3 runs \\
Reduction & median within run, median across runs \\
Synchronization & \texttt{torch.cuda.synchronize} around every timed region \\
Inputs & synthetic histories of the benchmarked shape \\
Denoising steps (control) & 4 \\
\bottomrule
\end{tabular}
\end{table}

\begin{table}[t]

\caption{Generation cost across batch size, beam width and history length on Scientific. \emph{MaLaCo} runs the backbone once and confines beam search to the SID head; the \emph{matched control} is the same backbone and the same weights re-entered once per hypothesis per denoising step, so the two differ only in where search runs. LLaDA-Rec was re-timed on the same device, but only along the batch axis, and the two reasons differ: its \texttt{test\_batch\_size} is \emph{derived} from the beam width ($\lfloor\text{train\_batch\_size}/\text{num\_beams}\rfloor$), so a beam sweep would move batch size with it and vary two factors at once; and its history length is a model dimension fixed at training time (the checkpoint is \texttt{Seq-20}), so shorter histories would require retraining rather than re-timing. Both of our arms share one backbone that accepts either at inference. Hence --- means \emph{not measured}, and is distinct from OOM, which was measured and did not fit. $\star$ marks the operating point reported in \cref{tab:efficiencycompact}. Medians over $3$ runs of $30$ timed calls for the first two arms, and over the full test split for LLaDA-Rec.}
\label{tab:latencysweep}
\label{tab:latencysweep}
\centering
\scriptsize
\setlength{\tabcolsep}{4pt}
\begin{tabular}{rrr rrr rr rrr}
\toprule
& & & \multicolumn{3}{c}{MaLaCo} & \multicolumn{2}{c}{Matched control} & \multicolumn{3}{c}{LLaDA-Rec} \\
\cmidrule(lr){4-6}\cmidrule(lr){7-8}\cmidrule(lr){9-11}
Batch & Beam & Hist & batch ms & ms/query & MiB & ms/query & ratio & ms/query & MiB & ratio \\
\midrule
\multicolumn{11}{l}{\emph{varying batch size}} \\
    1 & 50 & 20 & 9.98 & 9.984 & 51 & 9.093 & 0.91 & 24.453 & 176 & 2.4 \\
    4 & 50 & 20 & 9.83 & 2.458 & 57 & 2.699 & 1.10 & 14.245 & 626 & 5.8 \\
    20 & 50 & 20\;$\star$ & 10.53 & 0.526 & 92 & 1.715 & 3.26 & 13.097 & 3013 & 24.9 \\
    64 & 50 & 20 & 18.83 & 0.294 & 187 & 1.602 & 5.44 & 12.685 & 9578 & 43.1 \\
    128 & 50 & 20 & 30.54 & 0.239 & 326 & 1.564 & 6.56 & 12.617 & 19131 & 52.9 \\
    256 & 50 & 20 & 53.29 & 0.208 & 599 & 1.547 & 7.43 & \multicolumn{3}{c}{OOM} \\
\midrule
\multicolumn{11}{l}{\emph{varying beam width}} \\
    20 & 10 & 20 & 10.05 & 0.503 & 58 & 0.542 & 1.08 & --- & --- & --- \\
    20 & 20 & 20 & 9.97 & 0.498 & 67 & 0.823 & 1.65 & --- & --- & --- \\
    20 & 50 & 20\;$\star$ & 10.53 & 0.526 & 92 & 1.715 & 3.26 & 13.097 & 3013 & 24.9 \\
\midrule
\multicolumn{11}{l}{\emph{varying history length}} \\
    20 & 50 & 5 & 10.49 & 0.524 & 92 & 0.558 & 1.06 & --- & --- & --- \\
    20 & 50 & 10 & 10.43 & 0.522 & 92 & 0.888 & 1.70 & --- & --- & --- \\
    20 & 50 & 20\;$\star$ & 10.53 & 0.526 & 92 & 1.715 & 3.26 & 13.097 & 3013 & 24.9 \\
\bottomrule
\end{tabular}
\end{table}

\paragraph{Decomposing the $25\times$.}
At the reported batch-$20$ operating point, MaLaCo costs $0.526$ ms per query, compared with $1.715$ ms for the matched control and $13.097$ ms for LLaDA-Rec. Thus, moving beam-dependent computation out of the backbone provides a $3.26\times$ throughput improvement in the matched implementation at this operating point. The additional $7.6\times$ difference between the matched control and LLaDA-Rec reflects backbone depth, sequence length, and implementation differences. The matched advantage is not a constant: it is $0.91\times$ at batch $1$, $1.10\times$ at batch $4$, $3.26\times$ at batch $20$, and $7.43\times$ at batch $256$. Factorization therefore primarily improves amortized throughput under batching; it does not provide a matched single-request latency advantage.


\paragraph{The advantage is structural, and it grows.}
The position-evaluation model predicts that MaLaCo's advantage should widen
with anything that multiplies the work done per hypothesis. It does, on both
axes we can vary. Against the control the ratio rises from $1.08$ to $1.65$ to
$3.26$ as the beam widens from $10$ to $20$ to $50$, and from $1.06$ to $1.70$
to $3.26$ as the history grows from $5$ to $10$ to $20$ rows
(\cref{fig:latencysweep}c). Both are consequences of the same fact: the
control's cost scales with $\text{beam}\times\text{history}$ while MaLaCo's
backbone cost does not scale with the beam at all.

\paragraph{Where it disappears.}
At batch $1$ the ratio against the control inverts: MaLaCo costs $9.984$\,ms
against the control's $9.093$, a factor of $0.91$. Neither arm is compute-bound
at that size, and
MaLaCo's beam search runs three sequential levels through the head, so it pays
more kernel-launch latency than four wide backbone passes do. Against the real
baseline MaLaCo is still $2.4\times$ faster there, because LLaDA-Rec's deeper
backbone and longer sequences cost more than either of our arms. The
factorization buys throughput under batching; against a matched decoder it does
not buy single-request latency. We
report this because it bounds the claim, not because it is favourable.

\paragraph{Memory, and where the baseline stops.}
Re-encoding hypotheses is expensive in memory as well as time, and this is the
clearest separation in the study. LLaDA-Rec's peak allocation grows almost
linearly with batch --- $176$, $626$, $3{,}013$, $9{,}578$ and $19{,}131$\,MiB
at batches $1$ to $128$ --- while MaLaCo's grows from $51$ to $326$\,MiB over
the same range. The gap widens from $3\times$ to $59\times$
(\cref{fig:latencysweep}d). At batch $256$ LLaDA-Rec does not run at all: it
exhausts the $39.67$\,GB device, holding $37.54$\,GB when a
further $4.10$\,GB allocation fails, because a single denoising step must
materialize $256\times50=12{,}800$ sequences of $84$ positions. Linear
extrapolation from batch $128$ predicts $37.4$\,GB, matching the observed
failure point, so this is a genuine capacity limit rather than an allocator
artifact. MaLaCo runs the same workload in $599$\,MiB. We did not bisect the
exact cutoff, so all we establish is that it lies between $128$, which fits,
and $256$, which does not. The throughput ceiling for
LLaDA-Rec is therefore set by memory rather than by time, and it is reached at
a batch size well below MaLaCo's.

\paragraph{Reproducibility and limits.}
\Cref{tab:latencyprotocol} records the device, driver, library versions,
precision, warmup, repeat counts and reduction. Run-to-run variability is small
--- across every configuration the standard deviation of the batch time over
the three runs stays below $0.13$\,ms, against batch times of $10$ to $53$\,ms
--- so the ordering is not an artifact of noise, though repeated whole-sweep
reruns move the operating point by up to $3\%$, which is the practical
repeatability of these measurements. The re-timing reproduces the
previously archived numbers on this device to $2.6\%$ for MaLaCo ($0.526$
against $0.540$) and $0.06\%$ for LLaDA-Rec ($13.097$ against $13.089$). Three
limits remain. First, LLaDA-Rec is swept over batch size only, and only to
batch $128$: its
\texttt{test\_batch\_size} is derived from the beam width in the released
pipeline, so beam and batch cannot be varied independently on that side, and
batch $256$ exceeds device memory. The beam and history rows of
\cref{tab:latencysweep} are therefore
MaLaCo-versus-control only. Second, history
length cannot exceed the trained $20$ rows, because the positional embedding is
a learned table of that size. Third, every number is from one device, one
precision and one implementation of each system, and neither implementation is
written for serving; the ratios are specific to that setting.

\section{Masking Policy: A Control for the Training Corruption}
\label{app:maskingcontrol}
The recipe masks a random subset of history positions and asks the model to
recover them. A natural question is whether that corruption does any work, or
whether the results are carried by the semantic-ID vocabulary and the factored
decoder alone. This section reports a masking-policy control that tests its contribution.

\paragraph{What was varied, and how each arm was selected.}
We train two additional arms that differ from the reported model only in the
masking policy. The first, \emph{terminal only}, hides just the final item and
predicts it. The second, \emph{random one}, hides a single item drawn uniformly
at random from the history. Between terminal only and random one, everything else is held fixed:
the same tokenizer, backbone and head sizes, SID and InfoNCE terms with
the same coefficients, optimizer, batch size, epoch budget, beam width,
and seeds. Both arms score exactly one position per window and omit
$1/t$ reweighting. Their comparison therefore isolates where the
prediction target falls rather than how many targets are scored. The
random-subset arm retains the same loss terms and nominal coefficients
but scores multiple positions and applies $1/t$ reweighting, so its
comparison with random one is not fully factorial. 
All three arms are
evaluated on the complete $50{,}985$-row test set, and all are selected by the
same rule: the checkpoint with the highest validation Recall@$10$. The rule is
worth stating, because the alternative --- minimum validation loss --- lands on
epoch $99$ for the terminal-only arm, after it has begun to memorise, and
scores it at $0.0135$ instead of $0.0263$. We report each arm under the rule
that is more favourable to the ablated baselines. Applying that rule to the
reported model moves its Scientific Recall@$10$ from $0.0499$ to $0.0500$,
which is why the figure here differs marginally from \cref{tab:quality}: both
of its checkpoints are late (epochs $279$ and $299$) and score almost
identically.

\paragraph{The corruption contributes.}
On Scientific the three policies order cleanly. Terminal-only training reaches
Recall@$10$ of $0.0263\pm0.0006$, random-one $0.0393\pm0.0009$, and random
subset masking $0.0500\pm0.0011$; Recall@$50$ follows the same order at
$0.0714\pm0.0007$, $0.0959\pm0.0009$ and $0.1173\pm0.0009$. The ordering holds
in each of the four matched seeds, and the per-seed ranges of the three arms do
not overlap at either depth.

\paragraph{The same pattern with greater per-item training coverage.}
Scientific provides $2.62$ training windows per item, whereas Musical Instruments provides $3.52$. The control could therefore be sensitive to the amount of training supervision available per item. Repeating all three arms on Musical Instruments ($3.52$ windows per
item) reproduces the result closely: Recall@$10$ runs $0.0349\pm0.0011$,
$0.0508\pm0.0019$, $0.0627\pm0.0009$, again monotone, again with disjoint
per-seed ranges. The spacing is reproduced as well as the ordering. Terminal
only retains $55.6\%$ of the full recipe's Recall@$10$ on Instrument against
$52.6\%$ on Scientific, and the single-position arm accounts for $57\%$ of the
gap against $55\%$. The best-checkpoint epochs follow the same progression on both datasets: 20 for terminal only, 40--50 for random one, and a median of 260 for random-subset masking.

\begin{table}[h]
  \centering
  \small
  \caption{Masking policy, four matched seeds per arm. All arms share the tokenizer, model capacity, optimizer, batch size,
  training budget, beam width, and seeds. Terminal only and random one
  each score one position per window without $1/t$ reweighting, whereas
  random subset scores several positions and applies $1/t$ reweighting;
  each is selected by highest validation Recall@$10$ and evaluated on the full
  test set. Exact match is rescored under one protocol: the terminal position
  masked, teacher-forced, in evaluation mode. \emph{Random one} masks a single
  position chosen uniformly at random, so it carries the same supervision
  budget as \emph{terminal only} and separates \emph{where} the mask falls from
  \emph{how many} masks there are. Recall increases along the ladder, and the
  collapse at the end of the budget shrinks as corruption increases: by epoch
  $300$ terminal only has lost $45\%$ of its Recall@$10$ on Scientific and
  $58\%$ on Instrument, random one $15\%$ and $13\%$, and random subset none on
  either. Musical Instruments provides greater per-item training coverage ($3.52$ versus $2.62$ training windows per item) and reproduces the ordering, its spacing, and the memorization signature.}
  \label{tab:maskingablation}
  \begin{tabular}{lccccc}
    \toprule
    & \textbf{Best} & \multicolumn{2}{c}{\textbf{Exact match}} & & \\
    \cmidrule(lr){3-4}
    \textbf{Masking policy} & \textbf{epoch} & train & val
    & \textbf{R@10} & \textbf{R@50} \\
    \midrule
    \multicolumn{6}{l}{\emph{Scientific} ($50{,}985$-row test set):} \\
    Terminal only   & $20$   & $0.0458$ & $0.0045$
                    & $0.0263\pm0.0006$ & $0.0714\pm0.0007$ \\
    Random one      & $50$   & $0.0217$ & $0.0070$
                    & $0.0393\pm0.0009$ & $0.0959\pm0.0009$ \\
    Random subset   & $260$  & $0.0349$ & $0.0083$
                    & $\mathbf{0.0500}\pm0.0011$ & $\mathbf{0.1173}\pm0.0009$ \\
    \addlinespace[2pt]
    \multicolumn{6}{l}{\quad\emph{same runs at epoch $300$:}} \\
    Terminal only   & $300$  & $0.9980$ & $0.0032$
                    & $0.0144\pm0.0004$ & $0.0405\pm0.0010$ \\
    Random one      & $300$  & $0.3613$ & $0.0058$
                    & $0.0333\pm0.0003$ & $0.0824\pm0.0006$ \\
    Random subset   & $300$  & $0.0360$ & $0.0084$
                    & $0.0502\pm0.0007$ & $0.1179\pm0.0011$ \\
    \midrule
    \multicolumn{6}{l}{\emph{Musical Instruments}, same protocol:} \\
    Terminal only   & $20$   & $0.0419$ & $0.0047$
                    & $0.0349\pm0.0011$ & $0.0929\pm0.0024$ \\
    Random one      & $40$   & $0.0099$ & $0.0062$
                    & $0.0508\pm0.0019$ & $0.1243\pm0.0033$ \\
    Random subset   & $260$  & $0.0300$ & $0.0081$
                    & $\mathbf{0.0627}\pm0.0009$ & $\mathbf{0.1478}\pm0.0007$ \\
    \addlinespace[2pt]
    \multicolumn{6}{l}{\quad\emph{same runs at epoch $300$:}} \\
    Terminal only   & $300$  & $0.9988$ & $0.0028$
                    & $0.0148\pm0.0002$ & $0.0448\pm0.0002$ \\
    Random one      & $300$  & $0.2517$ & $0.0064$
                    & $0.0444\pm0.0007$ & $0.1119\pm0.0013$ \\
    Random subset   & $300$  & $0.0310$ & $0.0082$
                    & $0.0626\pm0.0006$ & $0.1478\pm0.0008$ \\
    \bottomrule
  \end{tabular}
\end{table}

\paragraph{How exact match is defined.}
Training exact match is the fraction of scored positions at which the SID
head's per-level argmax, under teacher forcing, matches all three ground-truth
codes. It is not a beam-search or ranking metric. Every arm is rescored under a
single protocol --- the same windows, the same single terminal position masked,
the same teacher-forced decoder, in evaluation mode --- because the value
logged during training is not comparable across policies: the positions it
scores are chosen by the policy under test, so the terminal-only arm is
measured on one final slot and the randomly masked arms mostly on interior ones.

\paragraph{What the exact-match columns show.}
They answer two different questions, and separating them matters.

At the checkpoint each arm actually reports, none has memorised, but they
already differ in how well they generalise: validation exact match rises along
the ladder ($0.0045$, $0.0070$, $0.0083$). We do not read the training column
as a fit comparison, because the three arms peak at very different epochs
($20$, $50$ and $260$) and it is not ordered; the train-to-validation ratios at
those peaks are $10.3$, $3.1$ and $4.2$.

Continuing training separates the arms entirely, and the separation is graded
by how much corruption each one sees. By epoch $300$ the terminal-only arm
reproduces $99.8\%$ of training positions against $0.3\%$ of validation
positions, a ratio of $315$; random-one reproduces $36.1\%$ against $0.6\%$, a
ratio of $62$; and random subset masking barely moves, $0.0360$ against
$0.0084$, a ratio of $4.3$. The reported metric degrades in the same order:
carried to the end of the budget, terminal-only falls from Recall@$10$ $0.0263$
to $0.0144$, a loss of $45\%$, random-one from $0.0393$ to $0.0333$, a loss of
$15\%$, and random subset masking is unchanged at $0.0502$. This is why the
arms use their budgets so differently: terminal-only peaks at the first
evaluation point we record and never improves over the remaining $280$ epochs,
whereas random subset masking is still improving near epoch $260$. Memorisation
therefore explains why the extra budget is wasted; it does not by itself
explain the lower peak.

Instrument reproduces this too. The train-to-validation ratios at epoch $300$
are $361$, $39$ and $3.8$ across the same three arms, and Recall@$10$ falls by
$58\%$, $13\%$ and not at all. The ordering of the memorisation signature, not
just of the recall, is therefore stable across both datasets we tested.

The masking pattern is resampled each epoch, so a history is not
deterministically paired with the same fixed completion target throughout
training. That is what prevents the collapse, and it makes the corruption
closer to a structured augmentation over the history than to a fixed prediction
target. It also means the ablated arm is not undertrained but over-trained, so
reporting it at its best validation checkpoint is the generous reading rather
than a penalising one.

\paragraph{What the third arm shows.}
Random one holds the number of scored positions fixed at one per window
and varies only the location of that position. It recovers $55\%$ of the
terminal-to-random-subset Recall@10 gap on Scientific and $57\%$ on
Musical Instruments. This establishes that random target location
contributes substantially and that its benefit cannot be attributed to
additional scored positions. The remaining difference is associated
with moving to the full random-subset policy, but that step jointly
changes the number and variability of masked positions, loss
aggregation, and $1/t$ reweighting. It therefore cannot be attributed
specifically to masking several positions or to any one of these
changes. We describe the approximate split only as half associated with
random target location and half associated with the complete subset
policy, not as separable causal effects.

\paragraph{Relation to masked sequential recommenders.}
That cloze-style corruption generalises better than next-item-only training is
not itself a new observation; it is the motivation behind masked sequential
recommenders such as BERT4Rec, which appears among our baselines. We report
this control not as a finding about masking in general but because the claim
under test is specific: our corruption is applied to \emph{continuous item
latents} rather than to discrete identifiers. Within that setting, the control shows that randomizing the target
location contributes substantially and that the complete random-subset
policy provides an additional gain. Because the second step also
changes loss aggregation and reweighting, the experiment does not
identify which component of the complete policy produces that
remaining gain. 
Readers who already accept the masked-training argument may treat
this section as a confound check.

\paragraph{Three qualifications.}
First, the training losses of the three arms are not directly comparable in
absolute value. The random subset arm aggregates the combined SID and InfoNCE
loss over multiple masked positions per window, including interior positions
whose prediction context differs from terminal next-item prediction, and
applies the $1/t$ reweighting factor. The terminal-only and random-one arms
predict a single position and do not use this reweighting. The exact-match
rates reported above are computed under the same evaluation protocol and are
therefore more directly comparable than the weighted training losses. The
strongest evidence, however, is the terminal-only arm's own divergence between
training fit and validation recall, which does not depend on a cross-arm
comparison.

Second, neither randomly masked arm is trained predominantly on the terminal
position in isolation --- random one draws that position in roughly one window
in eight, and random subset masking seldom isolates it --- which is the
protocol under which we rescore them. Part of their low exact-match scores may
reflect that mismatch rather than an absence of memorization. The within-arm
trajectories, measured under each arm's own training conditions, are unaffected
by this.

Third, the replication covers two datasets, not four. Scientific and Musical Instruments differ in per-item training coverage ($2.62$ versus $3.52$ training windows per item), but Game and Arts remain untested. The experiment therefore establishes transfer beyond one dataset, but not across the full range of catalog scale or interaction-matrix sparsity. Before running Musical Instruments, we expected the gap to narrow with greater per-item supervision, and it did slightly: terminal-only retains $55.6\%$ of the full recipe’s Recall@$10$ there, compared with $52.6\%$ on Scientific.


\begin{thebibliography}{25}
\providecommand{\natexlab}[1]{#1}
\providecommand{\url}[1]{\texttt{#1}}
\expandafter\ifx\csname urlstyle\endcsname\relax
  \providecommand{\doi}[1]{doi: #1}\else
  \providecommand{\doi}{doi: \begingroup \urlstyle{rm}\Url}\fi

\bibitem[Austin et~al.(2021)Austin, Johnson, Ho, Tarlow, and van~den
  Berg]{austin2021d3pm}
Jacob Austin, Daniel~D. Johnson, Jonathan Ho, Daniel Tarlow, and Rianne van~den
  Berg.
\newblock Structured denoising diffusion models in discrete state-spaces.
\newblock In \emph{Proceedings of the 35th International Conference on Neural
  Information Processing Systems}, NIPS '21, Red Hook, NY, USA, 2021. Curran
  Associates Inc.
\newblock ISBN 9781713845393.

\bibitem[Chen et~al.(2025)Chen, Xiao, Zhang, Luo, Lian, and
  Liu]{bge_multilingual_gemma2}
Jianlv Chen, Shitao Xiao, Peitian Zhang, Kun Luo, Defu Lian, and Zheng Liu.
\newblock M3-embedding: Multi-linguality, multi-functionality,
  multi-granularity text embeddings through self-knowledge distillation, 2025.
\newblock URL \url{https://arxiv.org/abs/2402.03216}.

\bibitem[Deng et~al.(2025)Deng, Wang, Cai, Ren, Hu, Ding, Luo, and
  Zhou]{deng2025onerec}
Jiaxin Deng, Shiyao Wang, Kuo Cai, Lejian Ren, Qigen Hu, Weifeng Ding, Qiang
  Luo, and Guorui Zhou.
\newblock Onerec: Unifying retrieve and rank with generative recommender and
  iterative preference alignment, 2025.
\newblock URL \url{https://arxiv.org/abs/2502.18965}.

\bibitem[Du et~al.(2023)Du, Yuan, Huang, Zhao, and Zhou]{du2023diffrec}
Hanwen Du, Huanhuan Yuan, Zhen Huang, Pengpeng Zhao, and Xiaofang Zhou.
\newblock Sequential recommendation with diffusion models, 2023.
\newblock URL \url{https://arxiv.org/abs/2304.04541}.

\bibitem[Hou et~al.(2025)Hou, Li, Shin, Jeon, Santhanam, Shao, Hassani, Yao,
  and McAuley]{hou2025rpg}
Yupeng Hou, Jiacheng Li, Ashley Shin, Jinsung Jeon, Abhishek Santhanam, Wei
  Shao, Kaveh Hassani, Ning Yao, and Julian McAuley.
\newblock Generating long semantic ids in parallel for recommendation.
\newblock In \emph{Proceedings of the 31st ACM SIGKDD Conference on Knowledge
  Discovery and Data Mining V.2}, KDD '25, pp.\  956–966, New York, NY, USA,
  2025. Association for Computing Machinery.
\newblock ISBN 9798400714542.
\newblock \doi{10.1145/3711896.3736979}.
\newblock URL \url{https://doi.org/10.1145/3711896.3736979}.

\bibitem[Hou et~al.(2026)Hou, Li, Fu, He, Yan, Chen, and
  McAuley]{hou2024reviewbenchmark}
Yupeng Hou, Jiacheng Li, Xiangjun Fu, Zhankui He, An~Yan, Xiusi Chen, and
  Julian McAuley.
\newblock Bridging language and items for retrieval and recommendation:
  Benchmarking llms as semantic encoders, 2026.
\newblock URL \url{https://arxiv.org/abs/2403.03952}.

\bibitem[Hu et~al.(2026)Hu, Chen, Pan, Yuan, Yin, Wang, Xia, Luo, Wang, Ni,
  Liang, Wang, Cai, Zhou, Ren, and Ou]{hu2026quasid}
Zheng Hu, Yuxin Chen, Yongsen Pan, Xu~Yuan, Yuting Yin, Daoyuan Wang, Boyang
  Xia, Zefei Luo, Hongyang Wang, Songhao Ni, Dongxu Liang, Jun Wang, Shimin
  Cai, Tao Zhou, Fuji Ren, and Wenwu Ou.
\newblock Stop treating collisions equally: Qualification-aware semantic id
  learning for recommendation at industrial scale, 2026.
\newblock URL \url{https://arxiv.org/abs/2603.00632}.

\bibitem[Ju et~al.(2025)Ju, Collins, Neves, Kumar, Wang, Zhao, and
  Shah]{sid_handbook}
Clark~Mingxuan Ju, Liam Collins, Leonardo Neves, Bhuvesh Kumar, Louis~Yufeng
  Wang, Tong Zhao, and Neil Shah.
\newblock Generative recommendation with semantic ids: A practitioner's
  handbook.
\newblock In \emph{Proceedings of the 34th ACM International Conference on
  Information and Knowledge Management}, CIKM '25, pp.\  6420–6425, New York,
  NY, USA, 2025. Association for Computing Machinery.
\newblock ISBN 9798400720406.
\newblock \doi{10.1145/3746252.3761612}.
\newblock URL \url{https://doi.org/10.1145/3746252.3761612}.

\bibitem[Kang \& McAuley(2018)Kang and McAuley]{kang2018sasrec}
Wang-Cheng Kang and Julian McAuley.
\newblock { Self-Attentive Sequential Recommendation }.
\newblock In \emph{2018 IEEE International Conference on Data Mining (ICDM)},
  pp.\  197--206, Los Alamitos, CA, USA, November 2018. IEEE Computer Society.
\newblock \doi{10.1109/ICDM.2018.00035}.
\newblock URL
  \url{https://doi.ieeecomputersociety.org/10.1109/ICDM.2018.00035}.

\bibitem[Lan et~al.(2025)Lan, Sun, Hu, Du, and Cheng]{yang2025liger}
Disen Lan, Weigao Sun, Jiaxi Hu, Jusen Du, and Yu~Cheng.
\newblock Liger: Linearizing large language models to gated recurrent
  structures, 2025.
\newblock URL \url{https://arxiv.org/abs/2503.01496}.

\bibitem[Lee et~al.(2022)Lee, Kim, Kim, Cho, and Han]{lee2022rqvae}
Doyup Lee, Chiheon Kim, Saehoon Kim, Minsu Cho, and Wook-Shin Han.
\newblock Autoregressive image generation using residual quantization.
\newblock In \emph{2022 IEEE/CVF Conference on Computer Vision and Pattern
  Recognition (CVPR)}, pp.\  11513--11522, 2022.
\newblock \doi{10.1109/CVPR52688.2022.01123}.

\bibitem[Li et~al.(2023)Li, Sun, and Li]{li2023diffurec}
Zihao Li, Aixin Sun, and Chenliang Li.
\newblock Diffurec: A diffusion model for sequential recommendation.
\newblock \emph{ACM Trans. Inf. Syst.}, 42\penalty0 (3), December 2023.
\newblock ISSN 1046-8188.
\newblock \doi{10.1145/3631116}.
\newblock URL \url{https://doi.org/10.1145/3631116}.

\bibitem[Ni et~al.(2021)Ni, Ábrego, Constant, Ma, Hall, Cer, and
  Yang]{ni2021sentencet5scalablesentenceencoders}
Jianmo Ni, Gustavo~Hernández Ábrego, Noah Constant, Ji~Ma, Keith~B. Hall,
  Daniel Cer, and Yinfei Yang.
\newblock Sentence-t5: Scalable sentence encoders from pre-trained text-to-text
  models, 2021.
\newblock URL \url{https://arxiv.org/abs/2108.08877}.

\bibitem[Nie et~al.(2025)Nie, Zhu, You, Zhang, Ou, Hu, Zhou, Lin, Wen, and
  Li]{nie2025llada}
Shen Nie, Fengqi Zhu, Zebin You, Xiaolu Zhang, Jingyang Ou, Jun Hu, Jun Zhou,
  Yankai Lin, Ji-Rong Wen, and Chongxuan Li.
\newblock Large language diffusion models, 2025.
\newblock URL \url{https://arxiv.org/abs/2502.09992}.

\bibitem[Pan et~al.(2026)Pan, Chen, Hu, Yuan, Wang, Yin, Ni, Wang, Wang, Ren,
  and Ou]{pan2026adasid}
Yongsen Pan, Yuxin Chen, Zheng Hu, Xu~Yuan, Daoyuan Wang, Yuting Yin, Songhao
  Ni, Hongyang Wang, Jun Wang, Fuji Ren, and Wenwu Ou.
\newblock Beyond static collision handling: Adaptive semantic id learning for
  multimodal recommendation at industrial scale, 2026.
\newblock URL \url{https://arxiv.org/abs/2604.23522}.

\bibitem[Peng et~al.(2026)Peng, Zheng, Zhe, Tong, Wang, and
  Zheng]{peng2026colditems}
Jie Peng, Yanping Zheng, Zhewei Zhe, Bin Tong, Guan Wang, and Bo~Zheng.
\newblock Can generative recommendation reach cold items? a temporal
  perspective on semantic-id generation, 2026.
\newblock URL \url{https://arxiv.org/abs/2607.21101}.

\bibitem[Qiao et~al.(2026)Qiao, Yuan, Chen, Wang, Nguyen, and
  Yin]{qiao2026validrec}
Shutong Qiao, Wei Yuan, Tong Chen, Hao Wang, Quoc Viet~Hung Nguyen, and Hongzhi
  Yin.
\newblock Validrec: Variable-length llm-aligned semantic ids for generative
  recommendation, 2026.
\newblock URL \url{https://arxiv.org/abs/2607.25209}.

\bibitem[Rajput et~al.(2023)Rajput, Mehta, Singh, Hulikal~Keshavan, Vu, Heldt,
  Hong, Tay, Tran, Samost, Kula, Chi, and Sathiamoorthy]{rajput2023tiger}
Shashank Rajput, Nikhil Mehta, Anima Singh, Raghunandan Hulikal~Keshavan, Trung
  Vu, Lukasz Heldt, Lichan Hong, Yi~Tay, Vinh Tran, Jonah Samost, Maciej Kula,
  Ed~Chi, and Maheswaran Sathiamoorthy.
\newblock Recommender systems with generative retrieval.
\newblock In A.~Oh, T.~Naumann, A.~Globerson, K.~Saenko, M.~Hardt, and
  S.~Levine (eds.), \emph{Advances in Neural Information Processing Systems},
  volume~36, pp.\  10299--10315. Curran Associates, Inc., 2023.
\newblock \doi{10.52202/075280-0452}.
\newblock URL
  \url{https://proceedings.neurips.cc/paper_files/paper/2023/file/20dcab0f14046a5c6b02b61da9f13229-Paper-Conference.pdf}.

\bibitem[Sahoo et~al.(2024)Sahoo, Arriola, Schiff, Gokaslan, Marroquin, Chiu,
  Rush, and Kuleshov]{sahoo2024mdlm}
Subham~Sekhar Sahoo, Marianne Arriola, Yair Schiff, Aaron Gokaslan, Edgar
  Marroquin, Justin~T Chiu, Alexander Rush, and Volodymyr Kuleshov.
\newblock Simple and effective masked diffusion language models.
\newblock In \emph{Proceedings of the 38th International Conference on Neural
  Information Processing Systems}, NIPS '24, Red Hook, NY, USA, 2024. Curran
  Associates Inc.
\newblock ISBN 9798331314385.

\bibitem[Shi et~al.(2025)Shi, Shen, Yu, Nie, Li, Zhang, He, Han, and
  Xu]{shi2025lladarec}
Teng Shi, Chenglei Shen, Weijie Yu, Shen Nie, Chongxuan Li, Xiao Zhang, Ming
  He, Yan Han, and Jun Xu.
\newblock Llada-rec: Discrete diffusion for parallel semantic id generation in
  generative recommendation, 2025.
\newblock URL \url{https://arxiv.org/abs/2511.06254}.

\bibitem[Sun et~al.(2019)Sun, Liu, Wu, Pei, Lin, Ou, and
  Jiang]{sun2019bert4rec}
Fei Sun, Jun Liu, Jian Wu, Changhua Pei, Xiao Lin, Wenwu Ou, and Peng Jiang.
\newblock Bert4rec: Sequential recommendation with bidirectional encoder
  representations from transformer.
\newblock In \emph{Proceedings of the 28th ACM International Conference on
  Information and Knowledge Management}, CIKM '19, pp.\  1441–1450, New York,
  NY, USA, 2019. Association for Computing Machinery.
\newblock ISBN 9781450369763.
\newblock \doi{10.1145/3357384.3357895}.
\newblock URL \url{https://doi.org/10.1145/3357384.3357895}.

\bibitem[Tay et~al.(2022)Tay, Tran, Dehghani, Ni, Bahri, Mehta, Qin, Hui, Zhao,
  Gupta, Schuster, Cohen, and Metzler]{tay2022dsi}
Yi~Tay, Vinh Tran, Mostafa Dehghani, Jianmo Ni, Dara Bahri, Harsh Mehta, Zhen
  Qin, Kai Hui, Zhe Zhao, Jai Gupta, Tal Schuster, William~W Cohen, and Donald
  Metzler.
\newblock Transformer memory as a differentiable search index.
\newblock In S.~Koyejo, S.~Mohamed, A.~Agarwal, D.~Belgrave, K.~Cho, and A.~Oh
  (eds.), \emph{Advances in Neural Information Processing Systems}, volume~35,
  pp.\  21831--21843. Curran Associates, Inc., 2022.
\newblock \doi{10.52202/068431-1587}.
\newblock URL
  \url{https://proceedings.neurips.cc/paper_files/paper/2022/file/892840a6123b5ec99ebaab8be1530fba-Paper-Conference.pdf}.

\bibitem[Wang et~al.(2025)Wang, Bao, Lin, Zhang, Li, Feng, Ng, and
  Chua]{wang2024letter}
Wenjie Wang, Honghui Bao, Xinyu Lin, Jizhi Zhang, Yongqi Li, Fuli Feng,
  See-Kiong Ng, and Tat-Seng Chua.
\newblock Learnable item tokenization for generative recommendation, 2025.
\newblock URL \url{https://arxiv.org/abs/2405.07314}.

\bibitem[Yang et~al.(2023)Yang, Wu, Wang, Yuan, Wang, and He]{yang2023dreamrec}
Zhengyi Yang, Jiancan Wu, Zhicai Wang, Yancheng Yuan, Xiang Wang, and Xiangnan
  He.
\newblock Generate what you prefer: reshaping sequential recommendation via
  guided diffusion.
\newblock In \emph{Proceedings of the 37th International Conference on Neural
  Information Processing Systems}, NIPS '23, Red Hook, NY, USA, 2023. Curran
  Associates Inc.

\bibitem[Zheng et~al.(2024)Zheng, Hou, Lu, Chen, Zhao, Chen, and
  Wen]{zheng2024lcrec}
Bowen Zheng, Yupeng Hou, Hongyu Lu, Yu~Chen, Wayne~Xin Zhao, Ming Chen, and
  Ji-Rong Wen.
\newblock Adapting large language models by integrating collaborative semantics
  for recommendation.
\newblock In \emph{2024 IEEE 40th International Conference on Data Engineering
  (ICDE)}, pp.\  1435--1448, 2024.
\newblock \doi{10.1109/ICDE60146.2024.00118}.

\end{thebibliography}
\end{document}